\documentclass[11pt]{article}
\usepackage[T1]{fontenc}
\usepackage[utf8]{inputenc}
\usepackage{amsmath,amssymb,amsthm,bm}
\usepackage{graphicx}
\usepackage{xcolor}
\usepackage{tikz}
\usetikzlibrary{positioning,shapes,arrows,decorations.markings,decorations.pathreplacing,patterns,calc}
\definecolor{light-gray}{gray}{0.75}
\usepackage{float}
\usepackage[section]{placeins}
\usepackage{booktabs}
\usepackage{enumerate}
\usepackage{algorithm}
\usepackage{algpseudocode}
\usepackage[round,authoryear]{natbib}
\usepackage[hidelinks]{hyperref}
\usepackage[margin=1in]{geometry}
\graphicspath{{./}}

\newtheorem{thmsec}{Theorem}[section]
\newtheorem{lemmasec}{Lemma}[section]
\newtheorem{propsec}{Proposition}[section]

\newtheorem{CorSec}{Corollary}[section]

\newtheorem{exsec}{Example}[section]

\title{Markov-induced pair-copula Bayesian networks for copula-scale inference}
\author{A. Kosgodagan-Dalla Torre$^{1}$ \quad T. G. Yeung$^{2}$ \quad O. Morales-N\'{a}poles$^{3}$\\[0.75em]
\small $^{1}$Institut de Math\'{e}matiques Appliqu\'{e}es, Universit\'{e} Catholique de l'Ouest -- LARIS, Angers, France\\
\small $^{2}$LS2N, IMT Atlantique, Nantes, France\\
\small $^{3}$Faculty of Civil Engineering and Geosciences, Delft University of Technology, Delft, The Netherlands}
\date{}

\begin{document}
\maketitle

\begin{abstract}
Markov processes provide a natural starting point for modelling temporal uncertainty because their states summarise predictive information and their transition laws connect observations across time. Yet translating these dynamics into flexible graphical dependence models, while retaining tractable conditional inference, remains challenging. Pair-copula Bayesian networks (PCBNs) can represent non-Gaussian dependence, although independently chosen factors need not preserve the specified process law. We develop a process-induced PCBN in which Markov order determines the chronological graph and the process distributions determine its pair-copula factors. Higher-order conditional copulae retain their conditioning-value dependence, which our second-order experiment shows to be important for conditional calibration. We then introduce Markov--Copula Bridge Inference to exploit the induced graph for reconstruction of unobserved states. For exact endpoint observations and directly evaluable long-lag kernels, analytical collapse reduces a single bridge calculation from $O(mM^2)$ dense quadrature to $O(M)$ work at fixed resolution. Controlled Cox--Ingersoll--Ross (CIR) simulations verify reconstruction accuracy, while a Treasury-rate illustration yields conditional uncertainty summaries and threshold probabilities. The approach links stochastic-process specifications, graphical dependence and efficient conditional inference within a coherent representation.
\end{abstract}

\section{Introduction}\label{chap4_intro}

Stochastic models describe systems whose states evolve continuously or across successive observation times, yet the quantities of interest are frequently observed only intermittently. This situation arises when reconstructing an unrecorded financial rate, assessing the condition of an engineering system between inspections, or inferring an unobserved environmental state. The inferential objective may be a missing value, a conditional interval, or the probability of an event occurring at an unobserved time. Such questions require a joint law across the observation times, not simply a collection of separate marginal models. They also require a principled account of which observations are informative for each query.

Markov processes provide a natural starting point whenever a current state, or a finite block of recent states, adequately summarises information about subsequent evolution. This finite-memory assumption replaces dependence on a potentially long history with transition laws that can be composed consistently across observation intervals. It is particularly useful when the sampling times are irregular, since the Chapman--Kolmogorov property links different time horizons. Moreover, conditional independence separates portions of a trajectory once suitable states are observed. These properties are central to missing-state inference, where the full history may be extensive but only a limited set of boundary states can be relevant. The Markov assumption remains a modelling choice whose adequacy must be assessed in the application. The question considered here is what graphical and computational structure follows once such a stochastic law has been specified.

Bayesian networks encode conditional-independence relations through directed acyclic graphs and local conditional distributions \citep{Pearl1988,Murphy2002}. Pair-copula Bayesian networks (PCBNs) add a flexible means of representing non-Gaussian dependence using conditional bivariate copula factors \citep{Elidan2010,Bauer2013,BauerEtAl2016}. Pair-copula constructions and vines offer related ways of assembling high-dimensional distributions from bivariate building blocks \citep{AasEtAl2009}. These methods are often developed by choosing or estimating a graph, margins and copula families. For a model already specified through stochastic dynamics, however, those components cannot be chosen independently without risking inconsistency with its finite-dimensional distributions. This motivates a representation in which the graph and the copula factors are both induced by the same underlying process.

Copulas have already proved useful for describing serial dependence in Markov processes. The copula product characterises temporal composition \citep{DarsowEtAl1992}, while diffusion-copula and time-series methods study transition dependence and its estimation \citep{ChenWuYi2009,BibbonaEtAl2016,BuEtAl2021}. Flexible vine time-series constructions further broaden the range of admissible serial and cross-sectional dependence patterns \citep{NaglerEtAl2022,ZhaoEtAl2022}. An important distinction nevertheless remains between characterising a bivariate time-copula and constructing an entire process-consistent graphical factorisation. The latter must specify the correct parent sets, conditional copula factors and conditioning distributions at every vertex, while preserving the original process law. This is especially consequential for processes with memory beyond the most recent state.

Recent work on vine-copula structural equation models illustrates how non-Gaussian conditional distributions can be assigned to nodes of a directed graph and how parent relations may be assessed from data \citep{Czado2025VineSEM}. This flexibility addresses an important limitation of Gaussian graphical specifications. A different consistency requirement arises when temporal dynamics have already been prescribed by a stochastic process. Copula factors specified at different observation lags must correspond to the same finite-dimensional distributions and respect transition composition across unequal intervals \citep{DarsowEtAl1992}. Separate lag-by-lag fits or independently chosen conditional factors need not satisfy this requirement. Deriving the graphical factors from a common transition system enforces this consistency at the representation stage, while the suitability of the Markov state and transition model remains a question for statistical validation.

The simplifying assumption creates another difficulty. A common modelling convention treats conditional pair-copulae as independent of the realised values of their conditioning variables, facilitating estimation and computation \citep{AcarEtAl2012,StoberEtAl2013}. A finite-order Markov property does not imply this invariance. Indeed, the graph identifies which variables a local conditional law depends on, but does not determine how the copula between two variables changes as the conditioning state varies. A process-induced PCBN must therefore accommodate non-simplified factors when they are required by the specified law. This matters whenever an inference or decision is conditional on a particular observed state, since aggregate goodness-of-fit may be insufficient to assess conditional probabilities at that state.

A related challenge is the computation of conditional distributions along partially observed trajectories. Standard forward--backward filtering and smoothing propagate likelihood information across observation times. In continuous-time models, guided diffusion bridges, data augmentation and Markov chain Monte Carlo techniques allow conditional paths to be reconstructed even when transition densities are unavailable or observations are noisy \citep{MiderSchauerVanDerMeulen2021,CorstanjeVanDerMeulenSchauer2023}. For Markov jump processes, bridge simulation can instead rely on time-reversal or uniformisation methods \citep{BaltazarLariosEsparza2025}. Conditional inference for general PCBNs also involves graph-dependent marginalisation, for which special orderings or sampling-based procedures may be needed \citep{DerumignyEtAl2025PCBN,HanebeckEtAl2025}. These approaches address valuable but different computational settings. In particular, reconstructing an entire latent path is not always necessary when the object of interest is a conditional marginal, a quantile or a threshold probability at one or two times.

For this more focused task, Markov structure offers a route between purely formal conditional-density identities and repeated numerical integration over every missing state. Exact observations can act as separators, and available long-lag transition kernels can encode the integration over intervening states. A process-induced PCBN makes the same relationships available through uniform-scale pair-copula factors. It thereby suggests an inference procedure which first identifies the evidence relevant to a query and then chooses between direct conditional evaluation and numerical message propagation. The gain sought is not a replacement for general smoothing or bridge-sampling algorithms, but a coherent and economical way to compute particular conditional distributions when the process structure and available kernels permit it.

A further issue concerns the interpretation of conditional uncertainty after evidence has been incorporated. Uniformisation by the process's unconditional margins does not generally produce uniform margins under the conditional law. Thus, a joint density expressed in the original copula-scale coordinates need not itself be a conditional copula density. Recent work on inference for vine and PCBN models emphasizes both the importance of conditional distributions and the integration required for arbitrary conditioning sets \citep{HanebeckEtAl2025,DerumignyEtAl2025PCBN}. For threshold-based assessments, this distinction matters because changes in individual conditional margins and changes in dependence affect joint event probabilities differently. The process-induced workflow retains the corresponding conditional margins when evaluating state-scale quantities and permits a posterior-marginal transformation when the conditional copula itself is of interest. Direct evaluation is particularly attractive when the evidence is exact and the relevant transition kernels are available.

The relevance of this problem extends to decisions made with incomplete temporal information. For example, an assessment of financing costs or rate-limit exceedances may depend on the probability that a short-term interest rate crossed a threshold between observations. Two-sided information is appropriate for a retrospective review of a historical interval, whereas a prospective decision must use only information available at the time. The distinction makes conditional distributions and explicit conditioning sets essential. As an illustration, we use Gaussian benchmarks and a non-Gaussian square-root diffusion, followed by observed three-month U.S. Treasury yields. The diffusion model supplies an analytically tractable reference for assessing how conditional probabilities are reconstructed. The data example shows how such probabilities can be interpreted under an estimated transition law.

Against this background, we develop a dynamic PCBN directly from the finite-dimensional laws of a finite-order Markov process. The chronological graph follows from its memory structure and the local pair-copula factors follow through conditional distributional decompositions. We then formulate Markov--Copula Bridge Inference (MCBI) to organise conditional calculations on that induced graph. The mathematical developments address exact and value-dependent copula factorisations, first-order time-copula inputs, graphical screening and the combination of direct bridge evaluation with message passing. The numerical study examines the consequences of simplifying conditional dependence and the behaviour of the resulting inference calculations in controlled and observed-data settings.

\section{Pair-copula Bayesian networks}
\label{chap4_sec:NPBN}
This section defines the PCBN notation used in this paper. A PCBN combines a directed acyclic graph $\mathcal D=(V,E)$ with univariate margins and pair-copula components attached to parent-child relationships. The graph carries conditional-independence information, while the pair-copulae provide flexible bivariate building blocks for the local conditional distributions. This separation is useful for Markov processes because the graph can be imposed by the Markov property, whereas the copula factors are induced by the finite-dimensional distributions of the process.

For a vertex $i\in V$, let $pa(i)$ denote its parents. If $pa(i)\neq\emptyset$, a parent ordering $<_i$ is fixed, and for $w\in pa(i)$ we write
\[
pa(i;w)=\{u\in pa(i):u<_i w\}.
\]
The family of $i$ is $\mathrm{fa}(i)=pa(i)\cup\{i\}$. These conventions follow the PCBN construction of \cite{Bauer2013,BauerEtAl2016}. The parent ordering determines which conditional pair-copulae appear in the decomposition of the local density $f_{i|pa(i)}$.

A copula $C$ is a distribution function on $[0,1]^2$ with uniform margins. If $X$ and $Y$ are continuous, Sklar's theorem gives the unique representation
\begin{equation}\label{eq:Copula}
F_{XY}(x,y)=C\{F_X(x),F_Y(y)\},
\end{equation}
with copula density $c$ whenever the joint density exists \citep{Sklar1959}. For continuous variables $X_1,\ldots,X_d$ represented by the graph vertices, the Bayesian-network density factorisation is
\begin{equation}\label{eq:CharactFactor}
f(x_1,\ldots,x_d)=\prod_{i\in V} f_{i|pa(i)}(x_i|\bm x_{pa(i)}),
\end{equation}
where $f_{i|pa(i)}=f_i$ if $pa(i)=\emptyset$.

The PCBN factorisation further decomposes the local conditional densities in \eqref{eq:CharactFactor}. Allowing explicit dependence on conditioning values,
\begin{equation}\label{eq:JointDistrib_PCBN_general}
f(\bm{x}) = \prod_{i\in V}\left[
 f_i(x_i)\prod_{w\in pa(i)}
 c_{i,w|D;\bm{x}_D}\left(F_{i|D}(x_i|\bm{x}_D),F_{w|D}(x_w|\bm{x}_D)\right)
\right],\qquad D=pa(i;w).
\end{equation}
The conditioning set $D$ in each factor is determined by its parent $w$ and the chosen ordering. The functions $F_{i|D}$ and $F_{w|D}$ are conditional distribution functions. In general, the copula density $c_{i,w|D;\bm{x}_D}$ may vary with $\bm{x}_D$. The simplifying assumption removes this last dependence, so that it can be written $c_{i,w|D}$. It does not remove conditioning from the marginal distribution functions \citep{AcarEtAl2012,BauerEtAl2016}.

This distinction is essential for the representation and inference results below. A Markov property determines which variables are parents of a vertex, but it does not determine whether a conditional copula is independent of the realised conditioning values. Therefore, when the paper refers to an exact Markov-induced pair-copula factorisation, conditional time-copulae are allowed to depend on conditioning values. When it refers to a simplified dynamic PCBN, the simplifying assumption is part of the model specification.

Rank correlations can label the dependence factors, but one rank correlation does not specify a general copula. Enumerate the parents as $i_1,\ldots,i_p$ in the chosen order and put $D_s=\{i_1,\ldots,i_{s-1}\}$. The edge summaries are
\begin{equation}\label{eq:CondRankCorr}
r(i,i_1),\qquad r(i,i_s\mid D_s=\bm{x}_{D_s}),\quad 2\leq s\leq p.
\end{equation}
In a non-simplified model these conditional rank correlations may vary with the conditioning values. Under the simplifying assumption they are constant in those values and can be written $r(i,i_s\mid D_s)$. Conversely, a constant rank correlation alone does not imply a constant conditional copula. A scalar rank parameter specifies an edge only after choosing a copula family for which that parameter identifies the copula. In the CIR example the process supplies the copula density explicitly, while Spearman's correlation is computed numerically or by simulation. Section~\ref{chap4_sec:DepFrame} gives the precise definitions.

The following standard factorisation is a conditional-Sklar formulation of the graphical PCBN construction of \cite{Bauer2013,BauerEtAl2016}.
\begin{thmsec}\label{th:NPBN}
Let $\mathcal D=(V,E)$ be a directed acyclic graph on $d$ vertices. Suppose that the joint distribution is absolutely continuous, factorises according to $\mathcal D$, and has the conditional densities required below. For any chosen parent ordering at each vertex, its density admits a pair-copula Bayesian-network representation of the form \eqref{eq:JointDistrib_PCBN_general}, with conditional copulae interpreted for almost every conditioning value. If these conditional copulae do not depend on the realised conditioning values, the representation is simplified.
\end{thmsec}
\begin{proof}
The graphical factorisation gives $f(\bm x)=\prod_{i\in V}f_{i|pa(i)}(x_i|\bm x_{pa(i)})$. Fix a vertex $i$ and enumerate its parents in the chosen order as $w_1,\ldots,w_p$. Set $D_\ell=\{w_1,\ldots,w_\ell\}$ and $D_0=\emptyset$. Write $u_\ell=F_{i|D_{\ell-1}}(x_i|\bm x_{D_{\ell-1}})$ and $v_\ell=F_{w_\ell|D_{\ell-1}}(x_{w_\ell}|\bm x_{D_{\ell-1}})$. Applying conditional Sklar's identity to $(X_i,X_{w_\ell})$ given $X_{D_{\ell-1}}=\bm x_{D_{\ell-1}}$ yields, wherever the conditional densities are defined and positive,
\[
\frac{f_{i|D_\ell}(x_i|\bm x_{D_\ell})}
     {f_{i|D_{\ell-1}}(x_i|\bm x_{D_{\ell-1}})}
=c_{i,w_\ell|D_{\ell-1};\bm x_{D_{\ell-1}}}(u_\ell,v_\ell).
\] Multiplying over $\ell$ telescopes the density ratios and gives $f_{i|pa(i)}=f_i\prod_{\ell=1}^p c_{i,w_\ell|D_{\ell-1};\bm x_{D_{\ell-1}}}$. Substituting these identities into the graphical factorisation proves \eqref{eq:JointDistrib_PCBN_general}. When $pa(i)=\emptyset$ the inner product is empty. Dropping dependence on conditioning values under the additional invariance assumption gives the simplified case.
\end{proof}

The next section specialises these graphical objects to time-indexed random variables generated by a Markov process. The distinctive feature is that the Markov order fixes the parent sets.

\section{Dependence framework for a $ k $-th order Markov process}
\label{chap4_sec:DepFrame}
Let $\bm X=\{X_t,t\geq0\}$ be a real-valued stochastic process observed on a finite lattice
\[
0=t_0<t_1<\cdots<t_n=\tau,
\qquad X_i=X_{t_i}.
\]
The construction uses the finite-dimensional distributions of $(X_0,\ldots,X_n)$. A process is called $k$-th order Markov on this lattice if, for every $i\geq1$,
\begin{equation}\label{eq:k_order_markov_property_compact}
f_{i|0,\ldots,i-1}(x_i|x_0,\ldots,x_{i-1})
=f_{i|pa(i)}(x_i|\bm x_{pa(i)}),
\end{equation}
where
\begin{equation}\label{eq:markov_parent_set_framework}
pa(i)=\{\max(0,i-k),\ldots,i-1\}.
\end{equation}
Thus each vertex depends on at most its $k$ immediate predecessors. The notation refers to the observation lattice. A continuous-time Markov process induces a first-order Markov structure on every finite grid, although its transition densities and margins may vary with the time increments.

For $i\neq j$, the bivariate distribution of $(X_i,X_j)$ can be written, when margins are continuous, as
\begin{equation}\label{eq:Copula_JointDistribX1X2}
F_{i,j}(x,y)=C_{i,j}\{F_i(x),F_j(y)\}.
\end{equation}
The copula $C_{i,j}$ is called the time-copula between $t_i$ and $t_j$. For a specified Markov process, the time-copula is determined by the finite-dimensional law and is not selected independently. With a conditioning set $D\subseteq\{0,\ldots,n\}\setminus\{i,j\}$, the conditional time-copula is defined by
\begin{equation}\label{eq:ConditionalTimeCopula}
F_{i,j|D}(x_i,x_j|\bm{x}_D)=C_{i,j|D;\bm{x}_D}\left(F_{i|D}(x_i|\bm{x}_D),F_{j|D}(x_j|\bm{x}_D)\right).
\end{equation}
The notation $C_{i,j|D;\bm{x}_D}$ records possible dependence on the realised conditioning values. The simplified case replaces it by $C_{i,j|D}$.

Copula partial derivatives encode conditional distribution functions. Wherever the derivatives exist,
\begin{equation}\label{eq:PartialDerivativeCopula}
\mathbb P(X_i\leq x|X_j=y)=\partial_2 C_{i,j}\{F_i(x),F_j(y)\}
\end{equation}
and
\begin{equation}\label{eq:PartialDerivativeCopula_2}
\mathbb P(X_j\leq y|X_i=x)=\partial_1 C_{i,j}\{F_i(x),F_j(y)\}
\end{equation}
These identities are used below in the first-order transition-copula formula. In the PCBN literature the same derivatives are often called $h$-functions.

Rank correlations provide compact dependence summaries attached to PCBN edges. For continuous margins, Spearman's rank correlation is
\begin{equation}\label{eq:Rank_Spearman}
r(i,j)=\mathrm{Corr}\{F_i(X_i),F_j(X_j)\}
=12\int_{[0,1]^2} C_{i,j}(u,v)\,du\,dv-3
\end{equation}
For a conditional time-copula, the same formula defines $r(i,j|D=\bm{x}_D)$ after replacing $C_{i,j}$ by $C_{i,j|D;\bm{x}_D}$. Under the simplifying assumption this value is independent of $\bm{x}_D$ and is written $r(i,j|D)$. Pearson autocorrelation is not generally sufficient to recover rank correlation. In the Gaussian case only,
\begin{equation}\label{eq:GaussianRankPearson}
r(i,j)=\frac{6}{\pi}\arcsin\left(\frac{\rho(i,j)}{2}\right)
\end{equation}
where $\rho(i,j)$ is the Pearson correlation. This is the convention used for Gaussian benchmarks, while for non-Gaussian process-induced copulae the copula-based formula in \eqref{eq:Rank_Spearman} remains the reference definition. In the CIR application below, for example, the time-copula density is explicit but Spearman's correlation is evaluated numerically or by simulation.

We now use the parent sets in \eqref{eq:markov_parent_set_framework} and the time-copula objects above to construct the dynamic PCBN induced by a $k$-th order Markov process.

\section{Representing Markov processes as a dynamic PCBN}
\label{chap4_sec:MP_NPBN}
We now state the Markov-induced representation. The graph is dynamic because vertices are ordered by time, and it is pair-copula based because the conditional densities generated by the Markov property are decomposed into bivariate copula components. The statement deliberately distinguishes the exact non-simplified factorisation from the simplified PCBN specification. This separation is necessary for the representation to hold for general Markov processes.

\begin{thmsec}\label{th:Markov_k_NPBN}
Let $(\Omega,\mathcal F,(\mathcal F_t)_{t\in[0,\tau]},\mathbb P)$ be a filtered probability space and let $0=t_0<\cdots<t_n=\tau$. Let $\bm X=(X_t)_{t\in[0,\tau]}$ be an adapted $k$-th order Markov process whose finite-dimensional law for $(X_{t_0},\ldots,X_{t_n})$ is absolutely continuous. Define
\[
V=\{0,1,\ldots,n\},\qquad pa(i)=\{\max(0,i-k),\ldots,i-1\}\ (i\in V\setminus\{0\}),\quad pa(0)=\emptyset,
\]
and
\[
E=\{(j,i): i=1,\ldots,n,\; j\in pa(i)\}.
\]
Then the density of $(X_{t_0},\ldots,X_{t_n})$ admits an exact Markov-induced pair-copula factorisation on $G=(V,E)$ in which conditional time-copulae may depend on the realised conditioning values. If all conditional time-copulae appearing in this factorisation satisfy the simplifying assumption, the same construction yields a simplified dynamic PCBN $\mathcal B=(\mathcal G,\mathcal P)$, where $\mathcal G=(V,E)$ and
\[
\mathcal P=(\mathcal P_{\bm X},\mathcal C_E,\mathcal R_E)
\]
collects the process margins $\mathcal P_{\bm X}$, the simplified conditional time-copulae $\mathcal C_E$ and the associated conditional rank correlations $\mathcal R_E$.
\end{thmsec}

\begin{proof}
Write $X_i=X_{t_i}$. Absolute continuity gives the chain-rule factorisation
\[
f_{0:n}(x_0,\ldots,x_n)=f_0(x_0)\prod_{i=1}^{n}f_{i|0,\ldots,i-1}(x_i|x_0,\ldots,x_{i-1}).
\]
The $k$-th order Markov property reduces each conditional density to $f_{i|pa(i)}(x_i|\bm x_{pa(i)})$. Hence
\begin{equation}\label{eq:MarkovJointDensity}
f_{0:n}(x_0,\ldots,x_n)=f_0(x_0)\prod_{i=1}^{n} f_{i|pa(i)}(x_i|\bm{x}_{pa(i)}).
\end{equation}
For each $i$, write the ordered parents from nearest to most distant as $w_1,\ldots,w_{d_i}$, where $d_i=|pa(i)|$, and set $D_{\ell-1}=\{w_1,\ldots,w_{\ell-1}\}$ with $D_0=\emptyset$. Repeated conditional Sklar decompositions give, for almost every conditioning value,
\begin{equation}\label{eq:explicit_markov_pcc_factor}
f_{i|pa(i)}(x_i|\bm x_{pa(i)})
=f_i(x_i)\prod_{\ell=1}^{d_i}
c_{i,w_\ell|D_{\ell-1};\bm x_{D_{\ell-1}}}
\left(
F_{i|D_{\ell-1}}(x_i|\bm x_{D_{\ell-1}}),
F_{w_\ell|D_{\ell-1}}(x_{w_\ell}|\bm x_{D_{\ell-1}})
\right).
\end{equation}
Substitution of \eqref{eq:explicit_markov_pcc_factor} into \eqref{eq:MarkovJointDensity} gives the exact non-simplified factorisation. If each conditional copula density is independent of the realised values $\bm x_{D_{\ell-1}}$, the same expression reduces to the value-independent specialisation of \eqref{eq:JointDistrib_PCBN_general} on the graph $G$.
\end{proof}

\begin{CorSec}\label{cor:simplified_markov_pcbn}
Under the assumptions of Theorem~\ref{th:Markov_k_NPBN}, suppose in addition that, for every $i$ and every ordered parent $w\in pa(i)$, the conditional time-copula $C_{i,w|pa(i;w);\bm x_{pa(i;w)}}$ does not depend on $\bm x_{pa(i;w)}$. Then the Markov-induced factorisation is a simplified dynamic PCBN of the form \eqref{eq:JointDistrib_PCBN_general}.
\end{CorSec}
\begin{proof}
The additional assumption makes every conditional pair-copula factor in \eqref{eq:explicit_markov_pcc_factor} invariant to its realised conditioning values. The graph and the process margins are unchanged, so the exact factorisation has the simplified PCBN form.
\end{proof}

The corollary identifies the value-independent specialisation of the exact construction. Its additional assumption concerns the conditional copula factors, whereas the parent sets and graph remain fixed by the Markov process.

\begin{exsec}\label{ex:non_simplified_markov}
Let $X_0,X_1,\varepsilon_2,\varepsilon_3,\ldots$ be independent standard normal variables and define $X_i=X_{i-1}X_{i-2}+\varepsilon_i$ for $i\geq2$. This is a second-order Markov process with absolutely continuous finite-dimensional laws. Conditional on $X_1=z$, the pair $(X_0,X_2)$ is Gaussian with correlation
\[
\rho_{0,2|1=z}=\frac{z}{\sqrt{1+z^2}}.
\]
Indeed, $X_2=zX_0+\varepsilon_2$ under this conditioning, so the covariance is $z$ and the variances are $1$ and $1+z^2$. With nearest-parent-first ordering, the factor $C_{2,0|1;z}$ therefore changes with $z$ and even changes the sign of its association. The process-induced factor therefore retains this dependence on the conditioning value.
\end{exsec}

For comparison, replacing the conditional copula by independence, while preserving $X_0\mid X_1=z\sim N(0,1)$ and $X_2\mid X_1=z\sim N(0,1+z^2)$, gives a Gaussian predictive approximation $q_0(y\mid x,z)=\phi(y;0,1+z^2)$. Its conditional expected logarithmic score regret relative to the true $p(y\mid x,z)=\phi(y;zx,1)$ is
\begin{equation}\label{eq:nonsimplified_score_regret}
\mathbb{E}\!\left[\log\frac{p(X_2\mid X_0,z)}{q_0(X_2\mid X_0,z)}\ \middle|\ X_1=z\right]
=\frac{1}{2}\log(1+z^2).
\end{equation}
Indeed, the two conditional quadratic residual terms have expectation one under the stated joint law, leaving the normal-variance logarithm. For $z\ne0$, the positive score regret quantifies the conditional predictive information lost under a value-independent approximation. Section~\ref{subsec:numerical_nonsimplified} evaluates an independently fitted constant-correlation approximation.

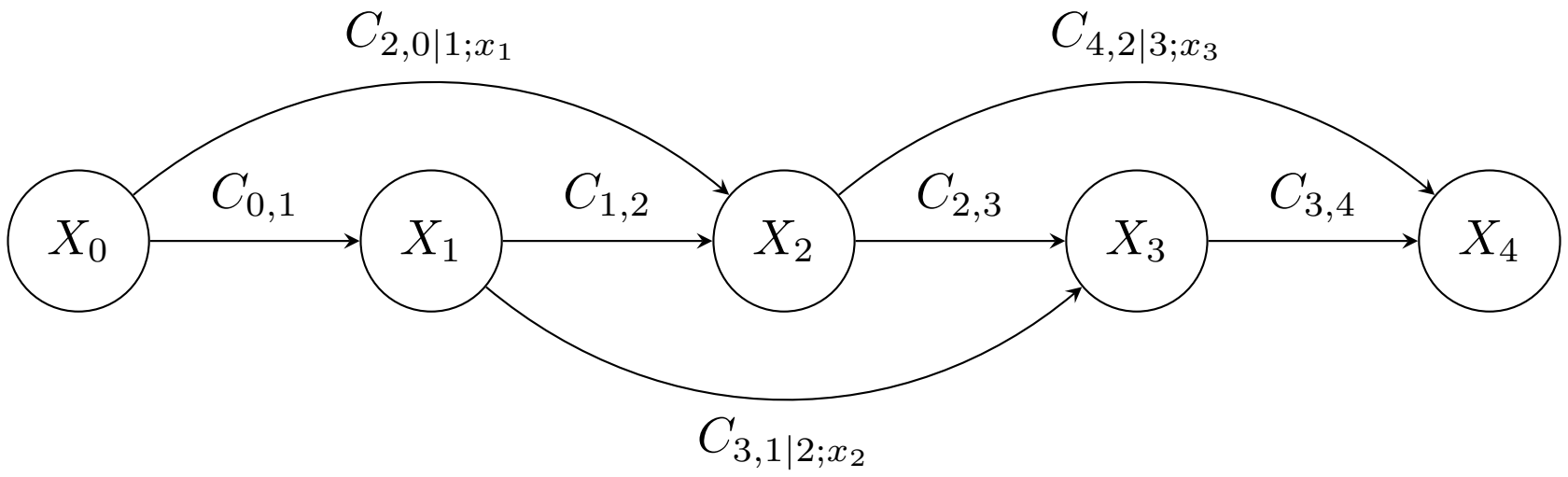
\begin{figure}
\centering
\begin{tikzpicture}[>=stealth, every node/.style={font=\small}]
\foreach \i in {0,...,4} {
 \node[circle,draw,minimum size=10mm] (x\i) at (2.5*\i,0) {$X_{\i}$};
}
\foreach \i/\j in {0/1,1/2,2/3,3/4} {
 \draw[->] (x\i) -- (x\j) node[midway,above] {$C_{\i,\j}$};
}
\draw[->] (x0) to[bend left=40] node[midway,above] {$C_{2,0|1;x_1}$} (x2);
\draw[->] (x1) to[bend right=40] node[midway,below] {$C_{3,1|2;x_2}$} (x3);
\draw[->] (x2) to[bend left=40] node[midway,above] {$C_{4,2|3;x_3}$} (x4);
\end{tikzpicture}
\caption{An exact second-order Markov-induced PCBN on five vertices. Each vertex has at most two previous states as parents, ordered nearest first. Adjacent edges use unconditional time-copulae; skip edges use conditional time-copulae, whose dependence on $x_j$ is retained unless the simplifying assumption holds.}
\label{fig:NPBN_MP}
\end{figure}

Figure~\ref{fig:NPBN_MP} illustrates the parent structure for $k=2$. In general, the graphical part is $V=\{0,\ldots,n\}$ and $E=\{(j,i):j\in pa(i)\}$. The probabilistic part consists of the process margins $F_i$, the conditional time-copulae attached to the chosen parent orderings, and the rank correlations computed from these copulae. The representation applies to a finite observation lattice, and changing this lattice may induce different marginal distributions and time-copulae even when the underlying continuous-time process is fixed.

For first-order Markov models, the graph reduces to a directed chain whose edge-copulae have the explicit transition-density form derived in the next section. Consequently, the CIR example and the MCBI algorithm use the general theorem through a particularly transparent first-order specialisation.

\section{Time-copulae induced by Markov transition laws}
\label{sec:finance_markov_time_copulae}
The preceding factorisation identifies the graph and conditional copula components for finite-order processes. To evaluate these factors in practice, it is useful to express them in terms of transition densities. We first obtain the general first-order formula, then examine Gaussian processes as benchmarks and a square-root diffusion as a non-Gaussian example. The construction depends on the specified stochastic law rather than on the application domain in which that law is used.

\subsection{General formula for first-order Markov time-copulae}
\label{subsec:first_order_time_copula_general_formula}
In a first-order chain every vertex has at most one parent. Hence $pa(i;w)=\emptyset$ on every edge, so the pair-copula factors are unconditional bivariate time-copulae and the simplifying assumption imposes no additional restriction. They can nevertheless be non-Gaussian, and their conditional state distributions still depend on the observed parent value. This contrasts with the value-dependent conditional pair copulae that may arise for higher Markov orders.

Let $\bm X$ be a real-valued first-order Markov process observed at $s<t$. Assume that $X_s$ and $X_t$ have continuous densities $f_s$ and $f_t$, positive on their support interiors. For a measurable set $A$, write $P_{s,t}(x,A)=\mathbb P(X_t\in A\mid X_s=x)$. Assume this conditional law has a Lebesgue density $p_{s,t}(x,y)$, so that
\[
P_{s,t}(x,dy)=p_{s,t}(x,y)\,dy.
\]
Here $p_{s,t}(x,y)$ is the density at the arrival state $y$ given the departure state $x$. Let $C_{s,t}$ be the copula of $(X_s,X_t)$; density identities are understood almost everywhere where their denominators are positive.

\begin{propsec}\label{prop:first_order_transition_copula_density}
Under the assumptions above, the time-copula density satisfies, for $u,v\in(0,1)$,
\begin{equation}\label{eq:first_order_time_copula_density_formula}
c_{s,t}(u,v)=
\frac{p_{s,t}\{F_s^{-1}(u),F_t^{-1}(v)\}}{f_t\{F_t^{-1}(v)\}}.
\end{equation}
Equivalently,
\begin{equation}\label{eq:transition_density_from_time_copula}
p_{s,t}(x,y)=c_{s,t}\{F_s(x),F_t(y)\}f_t(y).
\end{equation}
Moreover, the forward and backward $h$-functions satisfy
\begin{equation}\label{eq:forward_h_transition_cdf}
\partial_1 C_{s,t}\{F_s(x),F_t(y)\}=F_{t|s}(y|x),
\end{equation}
\begin{equation}\label{eq:backward_h_transition_cdf}
\partial_2 C_{s,t}\{F_s(x),F_t(y)\}=F_{s|t}(x|y).
\end{equation}
\end{propsec}

\begin{proof}
The joint density is $f_{s,t}(x,y)=f_s(x)p_{s,t}(x,y)$. Differentiating Sklar's representation gives $f_{s,t}(x,y)=c_{s,t}\{F_s(x),F_t(y)\}f_s(x)f_t(y)$, and comparison yields \eqref{eq:first_order_time_copula_density_formula}. The $h$-function identities follow by differentiating the copula distribution function with respect to the conditioning margin.
\end{proof}

\begin{CorSec}\label{cor:first_order_dynamic_pcbn_factorisation}
If $\bm X$ is first-order Markov on $t_0<\cdots<t_n$, then
\begin{equation}\label{eq:first_order_pcbn_factorisation}
f_{0:n}(x_0,\ldots,x_n)=
\prod_{i=0}^{n}f_i(x_i)
\prod_{i=1}^{n}c_{i-1,i}\{F_{i-1}(x_{i-1}),F_i(x_i)\}.
\end{equation}
Thus the dynamic PCBN graph is the chain $0\to1\to\cdots\to n$, with edge-copulae given by \eqref{eq:first_order_time_copula_density_formula}.
\end{CorSec}
\begin{proof}
The first-order Markov property gives $f_{0:n}=f_0\prod_{i=1}^n p_{i-1,i}$. Inserting \eqref{eq:transition_density_from_time_copula} into each transition and collecting the marginal factors yields \eqref{eq:first_order_pcbn_factorisation}.
\end{proof}

If the process is time-homogeneous and stationary with invariant distribution $F$ and density $f$, then the lag-$\Delta$ copula density is
\begin{equation}\label{eq:stationary_lag_delta_time_copula}
c_{\Delta}(u,v)=\frac{p_{\Delta}\{F^{-1}(u),F^{-1}(v)\}}{f\{F^{-1}(v)\}}.
\end{equation}
For $s<t<r$, the longer-lag copulae follow from the Markov composition identity
\begin{equation}\label{eq:time_copula_density_composition}
c_{s,r}(u,w)=\int_0^1c_{s,t}(u,v)c_{t,r}(v,w)\,dv.
\end{equation}
The identity is the density version of the copula product of \cite{DarsowEtAl1992}. The derivation also explains the analytical elimination of intermediate states used below.

\subsubsection{Long-lag composition}
Let $s<t<r$. By Chapman--Kolmogorov,
\[
p_{s,r}(x,z)=\int p_{s,t}(x,y)p_{t,r}(y,z)\,dy.
\]
Using $p_{s,t}(x,y)=c_{s,t}\{F_s(x),F_t(y)\}f_t(y)$ and $p_{t,r}(y,z)=c_{t,r}\{F_t(y),F_r(z)\}f_r(z)$, and dividing by $f_r(z)$, gives
\[
\frac{p_{s,r}(x,z)}{f_r(z)}=
\int c_{s,t}\{F_s(x),F_t(y)\}c_{t,r}\{F_t(y),F_r(z)\}f_t(y)\,dy.
\]
With $u=F_s(x)$, $w=F_r(z)$ and $v=F_t(y)$, this becomes \eqref{eq:time_copula_density_composition}.

 The edge Spearman correlation is still defined by
\begin{equation}\label{eq:first_order_edge_spearman}
r_{s,t}=12\int_{[0,1]^2}C_{s,t}(u,v)\,du\,dv-3,
\end{equation}
but it need not have a closed form when the copula is induced by a non-Gaussian transition law.

The transition-copula identity is particularly transparent for Gaussian processes, which provide a reference against which the non-Gaussian example can be understood.

\subsection{Gaussian benchmarks}
\label{subsec:gaussian_finance_models}
For jointly Gaussian Markov processes, all pair-copula factors are Gaussian and the simplifying assumption holds exactly.

\begin{CorSec}\label{cor:gaussian_markov_edge_copulae}
Suppose $(X_s,X_t)$ is non-degenerate bivariate Gaussian with Pearson correlation $\rho_{s,t}$. Then its time-copula is the Gaussian copula $C_{\rho_{s,t}}^G$ with density
\begin{equation}\label{eq:gaussian_time_copula_density}
c_{\rho_{s,t}}^G(u,v)=\frac{1}{\sqrt{1-\rho_{s,t}^{2}}}
\exp\left\{-\frac{\rho_{s,t}^{2}(z_u^2+z_v^2)-2\rho_{s,t}z_uz_v}{2(1-\rho_{s,t}^{2})}\right\},
\end{equation}
where $z_u=\Phi^{-1}(u)$ and $z_v=\Phi^{-1}(v)$. If the process has jointly Gaussian finite-dimensional distributions, its conditional pair-copulae are also Gaussian and do not depend on the realised conditioning values.
\end{CorSec}
\begin{proof}
Standardising the two Gaussian margins gives a bivariate normal distribution with correlation $\rho_{s,t}$. Dividing its density by the two standard normal marginal densities gives \eqref{eq:gaussian_time_copula_density}. For a jointly Gaussian vector, conditioning on a subvector yields a Gaussian law whose covariance matrix does not depend on the observed values. Its conditional copula therefore has the stated invariance.
\end{proof}

Brownian motion gives $\rho_{s,t}=\sqrt{s/t}$ for $0<s<t$ after excluding the deterministic initial point. Geometric Brownian motion has the same copula after the increasing logarithmic transformation. For the Ornstein--Uhlenbeck/Vasicek dynamics
\[
dX_t=\kappa(\theta-X_t)\,dt+\sigma\,dB_t,
\]
$B_t$ is standard Brownian motion and the stochastic integral is interpreted in the It\^o sense. The drift $\kappa(\theta-X_t)$ pulls the state towards $\theta$ at speed $\kappa>0$, while $\sigma>0$ sets the noise amplitude. In stationarity the correlation is $e^{-\kappa(t-s)}$. These cases validate the construction but do not exhibit a non-Gaussian process-induced edge-copula. Their role in the paper is therefore benchmark rather than application.

\subsection{The CIR process as a non-Gaussian affine example}
\label{subsec:cir_time_copula}
The Gaussian examples establish how transition laws generate familiar copula factors. To examine the same construction for a positive, non-Gaussian state process, we now consider the Cox--Ingersoll--Ross (CIR) diffusion. CIR is a mean-reverting square-root diffusion, related to Feller-type branching processes with immigration and widely used to model non-negative stochastic quantities \citep{Feller1951,CoxEtAl1985}. It became particularly prominent as a model for the instantaneous short rate, the theoretical continuously compounded interest rate over an infinitesimal maturity. In the numerical application we instead use the observed yield on U.S. Treasury securities at a constant three-month maturity (DGS3MO), which is a market yield rather than an observed instantaneous short rate \citep{FRED_DGS3MO}. CIR is useful here because its state-dependent volatility and explicit transition law provide a non-Gaussian test of process-to-copula construction.

Its dynamics are specified by the stochastic differential equation
\begin{equation}\label{eq:cir_sde}
dX_t=\kappa(\theta-X_t)\,dt+\sigma\sqrt{X_t}\,dB_t,
\qquad \kappa,\theta,\sigma>0.
\end{equation}
Here the noise amplitude is $\sigma\sqrt{X_t}$, so it depends on the current state. Under the Feller condition $2\kappa\theta\geq\sigma^2$, zero is unattainable when $X_0>0$ \citep{Feller1951,CoxEtAl1985}. Put, for $\Delta = t-s >0$,
\begin{equation}\label{eq:cir_basic_constants}
\rho=e^{-\kappa\Delta},\qquad
b=\frac{4\kappa}{\sigma^2},\qquad
a_\Delta=\frac{b}{1-\rho},\qquad
\nu=\frac{4\kappa\theta}{\sigma^2}.
\end{equation}
Let $g_{\nu,\lambda}$ and $G_{\nu,\lambda}$ denote the density and distribution function of a noncentral chi-square distribution with $\nu$ degrees of freedom and noncentrality $\lambda$. Write $g_\nu=g_{\nu,0}$, $G_\nu=G_{\nu,0}$ and $q_\nu=G_\nu^{-1}$. For departure and arrival states $x,y>0$, the transition density is
\begin{equation}\label{eq:cir_transition_density_explicit}
p_\Delta^{CIR}(x,y)=a_\Delta g_{\nu,a_\Delta\rho x}(a_\Delta y).
\end{equation}
For the actual process margins, set $u=F_s(x)$ and $v=F_t(y)$; then $x=F_s^{-1}(u)$ and $y=F_t^{-1}(v)$ give the copula-scale coordinates. Equivalently, the conditional state law is
\begin{equation}\label{eq:cir_scaled_noncentral_chi_square}
X_{t+\Delta}|X_t=x\;\overset{d}{=}\;a_\Delta^{-1}Y,
\qquad Y\sim\chi^2_{\nu}(a_\Delta\rho x),
\end{equation}
a standard representation in CIR and Heston-type models \citep{MalhamWiese2013}.

The invariant marginal distribution is Gamma with shape $\alpha=2\kappa\theta/\sigma^2=\nu/2$ and scale $\eta=\sigma^2/(2\kappa)=2/b$ \citep{CoxEtAl1985}. Thus, when the process is initialised in stationarity,
\begin{equation}\label{eq:cir_stationary_gamma_margin}
f_\infty(x)=\frac{x^{\alpha-1}e^{-x/\eta}}{\Gamma(\alpha)\eta^\alpha},\quad x>0,
\qquad bX_t\sim\chi^2_\nu.
\end{equation}
This specifies the margins before the time-copula is constructed.

The explicit CIR diffusion-copula density has already been derived in the diffusion-copula literature by \cite{BibbonaEtAl2016}. The following proposition expresses that established density using the noncentral chi-square transition law and embeds it within the induced PCBN factorisation. The associated conditional distribution functions are included to support the inference developments in Section~\ref{sec:Applic}.

\begin{propsec}\label{prop:cir_time_copula}
The CIR process in \eqref{eq:cir_sde} admits the following time-copula expressions and PCBN representation.
\begin{enumerate}[(i)]
\item For the process-induced marginal densities $f_s$ and $f_t$, positive on $(0,\infty)$, with $\Delta=t-s$,
\begin{equation}\label{eq:cir_time_copula_general}
c_{s,t}^{CIR}(u,v)=
\frac{a_{\Delta}\,g_{\nu,\lambda_\Delta(x_u)}(a_\Delta y_v)}{f_t(y_v)},
\end{equation}
where $x_u=F_s^{-1}(u)$, $y_v=F_t^{-1}(v)$ and $\lambda_\Delta(x_u)=a_\Delta\rho x_u$.
\item If the process is stationary, then $bX_t\sim\chi^2_\nu$ and
\begin{equation}\label{eq:cir_stationary_time_copula_chisquare}
c_\Delta^{CIR}(u,v)=\frac{1}{1-\rho}
\frac{g_{\nu,\lambda_u}\{q_v/(1-\rho)\}}{g_\nu(q_v)},
\qquad
q_u=q_\nu(u),\quad q_v=q_\nu(v),\quad \lambda_u=\frac{\rho}{1-\rho}q_u.
\end{equation}
\item The stationary forward $h$-function and the copula distribution function are
\begin{equation}\label{eq:cir_h_function}
h_\Delta^{CIR}(v|u)=G_{\nu,\lambda_u}\left(\frac{q_v}{1-\rho}\right),
\end{equation}
\begin{equation}\label{eq:cir_copula_distribution_integral}
C_\Delta^{CIR}(u,v)=\int_0^uG_{\nu,\frac{\rho}{1-\rho}q_\nu(r)}\left(\frac{q_v}{1-\rho}\right)dr.
\end{equation}
\item On an equally spaced stationary grid $t_i=i\Delta$,
\begin{equation}\label{eq:cir_stationary_pcbn_factorisation}
f(x_0,\ldots,x_n)=
\prod_{i=0}^{n} f_\infty(x_i)
\prod_{i=1}^{n}c_\Delta^{CIR}\{F_\infty(x_{i-1}),F_\infty(x_i)\}.
\end{equation}
\end{enumerate}
\end{propsec}

\begin{proof}
The transition density is $p_\Delta^{CIR}(x,y)=a_\Delta g_{\nu,a_\Delta\rho x}(a_\Delta y)$. Part (i) follows from Proposition~\ref{prop:first_order_transition_copula_density}. In stationarity, $F_\infty^{-1}(u)=q_u/b$ and $f_\infty(y)=b g_\nu(by)$, which gives part (ii) after substituting $a_\Delta=b/(1-\rho)$. Part (iii) is the transition distribution function written on the copula scale, and part (iv) follows from Corollary~\ref{cor:first_order_dynamic_pcbn_factorisation}. A Bessel-function form of \eqref{eq:cir_stationary_time_copula_chisquare} is given in Appendix~\ref{app:technical_derivations}.
\end{proof}

The CIR SDE and its PCBN representation describe the same one-step conditional law in different coordinates. For a lag $\Delta$, the correspondence is
\[
(\kappa,\theta,\sigma)\ \xrightarrow{\text{SDE}}\ p_\Delta^{CIR}(x,y)
\ \xrightarrow{\text{marginal transform}}\
c_\Delta^{CIR}(u,v)
=\frac{p_\Delta^{CIR}\{F_\infty^{-1}(u),F_\infty^{-1}(v)\}}
       {f_\infty\{F_\infty^{-1}(v)\}}.
\]
Hence an edge $X_t\to X_{t+\Delta}$ in the first-order PCBN has conditional density
\begin{equation}\label{eq:cir_pcbn_edge_equals_transition}
f_{t+\Delta|t}(y|x)
=f_\infty(y)c_\Delta^{CIR}\{F_\infty(x),F_\infty(y)\}
=p_\Delta^{CIR}(x,y).
\end{equation}
The graphical factor is exactly the SDE transition law after uniformisation. In particular,
\[
\mathbb E(X_{t+\Delta}\mid X_t=x)
=\int_0^1 F_\infty^{-1}(v)c_\Delta^{CIR}\{F_\infty(x),v\}\,dv
=\theta+(x-\theta)e^{-\kappa\Delta},
\]
which is the same conditional expectation obtained by taking expectations in the integrating-factor solution of the It\^o SDE; Proposition~\ref{prop:mcbi_sde_moments} gives the general semigroup identity. The identity provides an analytical bridge between conditional stochastic-process moments and graphical copula inference. Valuation questions would additionally introduce a pricing measure and discounted payoff expectation.

\begin{CorSec}\label{cor:cir_scale_cancellation}
In stationarity, the CIR time-copula depends on the parameters only through $\nu=4\kappa\theta/\sigma^2$ and $\rho=e^{-\kappa\Delta}$. In particular, the stationary scale of the Gamma margin cancels out of the copula density.
\end{CorSec}

\begin{proof}
Formula \eqref{eq:cir_stationary_time_copula_chisquare} contains the parameters only through $\nu$ and $\rho$. The Gamma scale $\eta=2/b$ enters through the factors $b^{-1}$ and $b$ in $F_\infty^{-1}$ and $f_\infty$, respectively, but cancels after the transformation to the uniform scale.
\end{proof}

The CIR edge-copula density is explicit through the same noncentral chi-square quantities as its transition density and can equivalently be written using Bessel functions. The copula distribution function \eqref{eq:cir_copula_distribution_integral} and the Spearman correlation are generally numerical because they involve noncentral chi-square probabilities and chi-square quantile functions. This is why the numerical section works with densities, quadrature and simulation-based rank diagnostics.

The parameters $\rho=e^{-\kappa\Delta}$ and $\nu=4\kappa\theta/\sigma^2$ convey different aspects of temporal dependence. The quantity $\rho$ controls the persistence of the time-copula at lag $\Delta$. At shorter lags or lower mean-reversion speeds, $\rho$ is close to one and the copula density concentrates near the diagonal, whereas for increasing lags it approaches independence. The parameter $\nu$ controls the shape inherited from the stationary Gamma margin and from the noncentral chi-square transition law. This is why the CIR copula is not simply a Gaussian copula with another correlation parameter. It reflects both mean reversion and the positivity constraint of the state process. In the numerical application, the fitted $\rho$ implies strong daily persistence. Longer lags are easier to visualise, but a contour plot alone does not quantify departure from a Gaussian copula.

Table~\ref{tab:finance_markov_pcbn_inputs} summarises the edge inputs supplied by these processes and their roles in validating or illustrating the construction. It also indicates why the CIR case requires non-Gaussian copula evaluation even though its transition law is explicit.

\begin{table}
\centering
\begin{tabular}{p{0.23\textwidth}p{0.35\textwidth}p{0.31\textwidth}}
\hline
Model & Time-copula input & Role in the paper \\
\hline
Brownian motion & Gaussian copula with $\rho_{s,t}=\sqrt{s/t}$ for $0<s<t$ & Validates the construction in a classical Gaussian case. \\
Geometric Brownian motion & Same Gaussian copula after logarithmic transformation & Shows invariance under increasing marginal transformations. \\
OU/Vasicek & Gaussian copula with stationary correlation $e^{-\kappa\Delta}$ & Gaussian affine benchmark. \\
CIR & Noncentral chi-square transition density divided by the arrival marginal density; stationary form \eqref{eq:cir_stationary_time_copula_chisquare} & Main non-Gaussian affine case and empirical illustration. \\
\hline
\end{tabular}
\caption{Process-induced time-copula inputs for Gaussian benchmarks and the non-Gaussian CIR application.}
\label{tab:finance_markov_pcbn_inputs}
\end{table}

The next section turns this representation into a conditioning problem. The key point is that the Markov-induced graph screens off irrelevant evidence before any numerical integration is carried out.

\section{Conditioning}
\label{chap4_sec:Conditioning}
Conditioning is the inference operation naturally suggested by a Bayesian-network representation. For a query vertex, the graph should indicate which observations are relevant and which are screened off. In a Markov-induced PCBN, chronological screening propagates information through transition kernels or the corresponding time-copulae.

Let $v\in V$ and $J\subseteq V\setminus\{v\}$. Whenever $f_J(\bm x_J)>0$,
\begin{equation}\label{eq:CondDistrib}
F_{v|J}(y|\bm{x}_J)=\frac{\int_{-\infty}^{y}f_{\{v\}\cup J}(x_v,\bm{x}_J)\,dx_v}{f_J(\bm{x}_J)}.
\end{equation}

Thus conditional inference requires the two marginal densities $f_{\{v\}\cup J}$ and $f_J$, followed by a one-dimensional integral. Direct marginalisation from an $(n+1)$-variate joint density integrates over $n-|J|$ and $n+1-|J|$ variables for these two objects, respectively. The resulting identity is most useful when graphical screening reduces the number of required integrations. The graph becomes useful when it reduces these sets or allows the integrals to be collapsed analytically. In a generic PCBN, this may require multi-dimensional marginalisation \citep{BauerEtAl2016}. In the Markov-induced case, the chronological graph and its conditional-independence structure restrict the variables relevant for the required marginalisation, for both forward and backward inference.

We begin with first-order processes, for which the relevant separating states can be identified particularly simply.

\subsection{First-order conditioning by nearest observations}
\label{subsec:first_order_conditioning}
Assume first that the process is first-order Markov. Let $J\subseteq\{0,\ldots,n\}\setminus\{v\}$ be the observed set and define, when they exist,
\begin{equation}\label{eq:nearest_observed_indices}
\ell=\max\{j\in J:j<v\},\qquad r=\min\{j\in J:j>v\}.
\end{equation}
The closest exactly observed predecessor and successor reduce the effective evidence set from $|J|$ values to at most two and screen off all more distant observations. This follows from the local Markov property, since observations outside the interval do not further affect the interior state given its two nearest boundary states.

\begin{lemmasec}\label{lem:first_order_graph_screening}
Let $0\to1\to\cdots\to n$ be the first-order Markov-induced graph. If $\ell<v<r$ are observed and no observed vertex lies strictly between $\ell$ and $v$ or between $v$ and $r$, then
\[
X_v\perp X_{J\setminus\{\ell,r\}}\mid (X_\ell,X_r).
\]
\end{lemmasec}

\begin{proof}
In the undirected moralised chain associated with the first-order graph, every path from $v$ to an observed vertex left of $\ell$ passes through $\ell$, and every path from $v$ to an observed vertex right of $r$ passes through $r$. Conditioning on $(X_\ell,X_r)$ therefore separates $v$ from all more distant observed vertices. Equivalently, the same conclusion follows from the Markov transition factorisation.
\end{proof}

\begin{propsec}\label{prop:first_order_nearest_neighbour_conditioning}
Let $\bm X$ be a first-order Markov process satisfying the assumptions of Corollary~\ref{cor:first_order_dynamic_pcbn_factorisation}. If both $\ell$ and $r$ in \eqref{eq:nearest_observed_indices} exist and $p_{\ell,r}(x_\ell,x_r)>0$, then
\begin{equation}\label{eq:first_order_bridge_density_transition}
f_{v|J}(x|\bm x_J)=\frac{p_{\ell,v}(x_\ell,x)p_{v,r}(x,x_r)}{p_{\ell,r}(x_\ell,x_r)}.
\end{equation}
Equivalently, in time-copula form,
\begin{equation}\label{eq:first_order_bridge_density_copula}
f_{v|J}(x|\bm x_J)=f_v(x)\,
\frac{c_{\ell,v}\{F_\ell(x_\ell),F_v(x)\}c_{v,r}\{F_v(x),F_r(x_r)\}}{c_{\ell,r}\{F_\ell(x_\ell),F_r(x_r)\}}.
\end{equation}
If only $\ell$ exists, then $f_{v|J}(x|\bm x_J)=p_{\ell,v}(x_\ell,x)$; if only $r$ exists, then $f_{v|J}(x|\bm x_J)=f_v(x)c_{v,r}\{F_v(x),F_r(x_r)\}$. If $J=\emptyset$, then $f_{v|J}=f_v$.
\end{propsec}
\begin{proof}
Assume first that both closest observed neighbours $\ell$ and $r$ exist. By the first-order Markov factorisation, the joint density of $X_v$ and the observed variables can be written as
\[
A(\bm x_{J^-},x_\ell)p_{\ell,v}(x_\ell,x)p_{v,r}(x,x_r)B(x_r,\bm x_{J^+}),
\]
where $J^- =J\cap\{0,\ldots,\ell-1\}$ and $J^+=J\cap\{r+1,\ldots,n\}$. After integrating over $x$, Chapman--Kolmogorov gives
\[
\int p_{\ell,v}(x_\ell,x)p_{v,r}(x,x_r)\,dx=p_{\ell,r}(x_\ell,x_r).
\]
The factors $A$ and $B$ cancel in the conditional-density ratio, yielding \eqref{eq:first_order_bridge_density_transition}. The copula form follows from \eqref{eq:transition_density_from_time_copula}. If only one neighbour exists, the same factorisation leaves only the corresponding forward or backward transition term; the case with no observations is immediate.
\end{proof}

Proposition~\ref{prop:first_order_nearest_neighbour_conditioning} links the local graphical representation to standard Markov smoothing. Gaussian models yield closed-form conditionals, while non-Gaussian affine examples such as CIR provide explicit densities whose quantiles may require numerical evaluation.

For higher Markov orders, the same screening idea must be applied to separator blocks rather than individual states.

\subsection{Interval marginalisation beyond first order}
\label{subsec:higher_order_interval_conditioning}
For a $k$-th order Markov process, or for queries involving several unobserved variables, the relevant object is still a marginal density of the form $f_I$. Writing $I$ for the retained indices, the interval representation below integrates over $b-a+1-|I|$ variables rather than the $n+1-|I|$ variables outside $I$ in the full lattice, where $a=\min I$ and $b=\max I$. The reduction removes $a+(n-b)$ integration variables when the initial block marginal $f_{a:d}$ is available. Constructing that marginal from an initial distribution may require a separate propagation calculation. For $k>1$, screening relies on observed separator sets such as complete blocks of $k$ consecutive states, rather than two individual endpoints.

\begin{propsec}\label{prop:MarkovIntervalMarginal}
Let $\bm X$ satisfy the assumptions of Theorem~\ref{th:Markov_k_NPBN}. For a non-empty set $I\subseteq\{0,\ldots,n\}$, set $a=\min I$, $b=\max I$, $L(I)=\{a,a+1,\ldots,b\}$ and $J_I=L(I)\setminus I$. Put $d=\min(b,a+k-1)$. Then
\begin{equation}\label{eq:IntervalMarginal}
f_I(\bm x_I)=\int_{\mathbb R^{|J_I|}}f_{a:b}(\bm x_{a:b})\,d\bm x_{J_I},
\end{equation}
where
\begin{equation}\label{eq:IntervalDensity}
f_{a:b}(\bm x_{a:b})=f_{a:d}(\bm x_{a:d})\prod_{i=d+1}^{b}f_{i|i-1,\ldots,i-k}(x_i|x_{i-1},\ldots,x_{i-k}).
\end{equation}
Each transition density in \eqref{eq:IntervalDensity} can be decomposed by the Markov-induced pair-copula expansion of Theorem~\ref{th:Markov_k_NPBN}.
\end{propsec}
\begin{proof}
Equation \eqref{eq:IntervalMarginal} is the definition of the marginal density obtained from the joint density on the interval $L(I)$. Applying the chain rule to $(X_a,\ldots,X_b)$ gives
\[
f_{a:b}=f_{a:d}\prod_{i=d+1}^{b}f_{i|a,\ldots,i-1}.
\]
For $i\geq d+1$, the variables $X_{i-k},\ldots,X_{i-1}$ belong to the interval already generated, so the $k$-th order Markov property implies $f_{i|a,\ldots,i-1}=f_{i|i-1,\ldots,i-k}$. This proves \eqref{eq:IntervalDensity}. The pair-copula expansion of each transition density is the one used in Theorem~\ref{th:Markov_k_NPBN}.
\end{proof}

Proposition~\ref{prop:MarkovIntervalMarginal} identifies the interval over which marginalisation is necessary. It motivates the inference procedure below, which first uses available separators and then evaluates the required conditional density.

\section{Markov--Copula Bridge Inference}
\label{sec:Applic}
The previous section establishes how exact observations screen off parts of a Markov trajectory. MCBI turns this separation into a conditional calculation using the pair-copula factors derived from the process. For exact endpoint states, directly available long-lag kernels allow the missing intermediate states to be eliminated before quadrature. Otherwise, forward--backward integral messages retain the information from the observation likelihoods. The method is designed to evaluate specified conditional marginals and functionals, complementing the broader path-reconstruction methods discussed in the Introduction.

Let $U_i=F_i(X_i)$. For a first-order Markov-induced PCBN, Corollary~\ref{cor:first_order_dynamic_pcbn_factorisation} gives the copula density
\begin{equation}\label{eq:mcbi_copula_chain_density}
g(u_0,\ldots,u_n)=\prod_{i=1}^{n}c_{i-1,i}(u_{i-1},u_i).
\end{equation}
This chain structure is the graphical advantage of the Markov-induced PCBN. It converts conditional inference into a problem with bivariate edge potentials on $[0,1]^2$ and univariate messages on $[0,1]$.

\subsection{Exact evidence and bridge densities}
\label{subsec:mcbi_exact_evidence}
Suppose that $X_\ell=x_\ell$ and $X_r=x_r$ are the closest observed predecessor and successor of a query index $q$, with $\ell<q<r$. Set $u_\ell=F_\ell(x_\ell)$ and $u_r=F_r(x_r)$. By Proposition~\ref{prop:first_order_nearest_neighbour_conditioning}, the copula-scale conditional density of $U_q$, for $c_{\ell,r}(u_\ell,u_r)>0$, is
\begin{equation}\label{eq:mcbi_exact_bridge_density_u}
\pi_q(u|u_\ell,u_r)=
\frac{c_{\ell,q}(u_\ell,u)c_{q,r}(u,u_r)}{c_{\ell,r}(u_\ell,u_r)}.
\end{equation}
The denominator is the Markov-composition normalising constant. On the original scale,
\begin{equation}\label{eq:mcbi_exact_bridge_density_x}
f_{q|J}(x|\bm x_J)=\pi_q\{F_q(x)|u_\ell,u_r\}f_q(x).
\end{equation}
One-sided evidence gives the corresponding forward or backward edge density. Thus, with directly evaluable long-lag transition copulae, a single exact bridge query takes $O(M)$ work on an $M$-point grid at fixed evaluation precision; Proposition~\ref{prop:mcbi_complexity} states and proves the comparison with dense messages.

The same idea applies to a pair of interior query points. If $\ell<q_1<q_2<r$, then
\begin{equation}\label{eq:mcbi_pair_bridge_density}
\pi_{q_1,q_2}(u,v|u_\ell,u_r)=
\frac{c_{\ell,q_1}(u_\ell,u)c_{q_1,q_2}(u,v)c_{q_2,r}(v,u_r)}{c_{\ell,r}(u_\ell,u_r)}.
\end{equation}
Equation \eqref{eq:mcbi_pair_bridge_density} is the object visualised in the numerical section. It compares the unconditional pair density $c_{q_1,q_2}$ with the same pair after endpoint information has been propagated through the Markov graph. The posterior density $\pi_{q_1,q_2}$ is expressed in the original uniform coordinates, but its conditional margins need not be uniform. It is therefore a conditional density on the copula scale, not in general a conditional copula density. The latter would require another transformation using the posterior marginal distribution functions.

For completeness, let $H_1,H_2$ and $h_1,h_2$ be the posterior marginal distribution functions and densities of this pair, conditional on the endpoints. Its conditional copula density is
\begin{equation}\label{eq:posterior_copula_transform}
\widetilde c(a,b\mid u_\ell,u_r)=
\frac{\pi_{q_1,q_2}\{H_1^{-1}(a),H_2^{-1}(b)\mid u_\ell,u_r\}}
{h_1\{H_1^{-1}(a)\}h_2\{H_2^{-1}(b)\}},
\end{equation}
where the denominator is positive. This change of variables separates changes in marginal location and spread from changes in copula dependence. A first-order chain has unconditional edge copulae, but that fact does not imply that the copula in \eqref{eq:posterior_copula_transform} is invariant to endpoint values.

Exact-state screening is no longer sufficient when observations constrain states probabilistically rather than fixing them. This leads to the message-passing form.

\subsection{Message-passing form}
\label{subsec:mcbi_noisy_evidence}
The same construction extends to observations that are conditionally independent given the latent states, with each observation depending only on its corresponding state. Noisy measurements do not fix those states and generally do not screen off more distant evidence. All relevant likelihoods must therefore be retained or summarised by boundary messages; a nearest-noisy-observation pruning rule would be invalid. If observation $Y_j=y_j$ contributes $L_j(x_j)=p(y_j|x_j)$, define the copula-scale potential $\varphi_j(u)=L_j\{F_j^{-1}(u)\}$ and set $\varphi_j\equiv1$ at unobserved nodes. The posterior density in the original copula coordinates is proportional to
\begin{equation}\label{eq:mcbi_posterior_copula_density}
\prod_{i=1}^{n}c_{i-1,i}(u_{i-1},u_i)\prod_{j=0}^{n}\varphi_j(u_j).
\end{equation}
Forward and backward messages are
\begin{equation}\label{eq:mcbi_forward_messages}
\alpha_i(u)=\varphi_i(u)\int_0^1\alpha_{i-1}(v)c_{i-1,i}(v,u)\,dv,
\end{equation}
\begin{equation}\label{eq:mcbi_backward_messages}
\beta_i(u)=\int_0^1c_{i,i+1}(u,v)\varphi_{i+1}(v)\beta_{i+1}(v)\,dv.
\end{equation}
Use $\alpha_0=\varphi_0$ and $\beta_n\equiv1$. The posterior marginal of $U_q$ is proportional to $\alpha_q(u)\beta_q(u)$. Under these definitions $\varphi_q$ occurs only in $\alpha_q$, so no division by the node likelihood is required. This noisy-evidence form is not used in the empirical illustration below, and is the standard forward--backward recursion expressed with process-induced copula factors.

\subsection{Algorithm and numerical implementation}
\label{subsec:mcbi_algorithm}
Algorithm~\ref{alg:mcbi} separates exact-endpoint collapse from inference with noisy observations. The distinction determines both which evidence can be discarded and the cost of the remaining computation.
\begin{algorithm}[htbp]
\caption{Markov--Copula Bridge Inference (MCBI)}\label{alg:mcbi}
\begin{algorithmic}[1]
\Require Observation lattice; margins $F_i$; adjacent or long-lag copula densities; exact evidence and/or node likelihoods; query $q$; ordered interior quadrature nodes $z_j$ and weights $w_j$, $1\leq j\leq M$.
\Ensure Conditional density and requested functionals of $X_q$.
\State Transform exact evidence to $u_i=F_i(x_i)$ and noisy evidence to $\varphi_i(u)=L_i\{F_i^{-1}(u)\}$.
\State Find the nearest exact boundary states, if present; discard evidence beyond these separators, retaining all interior noisy likelihoods.
\If{only exact evidence remains and required long-lag copulae are directly evaluable}
  \State Evaluate \eqref{eq:mcbi_exact_bridge_density_u}, or its one-sided form, at each $z_j$.
\Else
  \State Run \eqref{eq:mcbi_forward_messages}--\eqref{eq:mcbi_backward_messages} on the retained chain, with exact boundary values or the appropriate boundary messages; form $\alpha_q(z_j)\beta_q(z_j)$.
\EndIf
\State Evaluate products in log scale and check the unnormalised quadrature mass against the exact normaliser where available, then normalise with the quadrature weights.
\State Refine the quadrature and check tail truncation until the requested functionals are stable to the chosen tolerance.
\State Transform the density by \eqref{eq:mcbi_exact_bridge_density_x} and compute the CDF, quantiles or expectations.
\end{algorithmic}
\end{algorithm}

Short-lag copula densities can be sharply concentrated. Evaluate products by adding log densities and subtract the largest finite log weight before exponentiation; this prevents overflow, underflow and loss of relative weights. For CIR, use log-density routines for the noncentral chi-square law and compute $1-e^{-\kappa\Delta}$ with a cancellation-resistant routine at small $\Delta$. Log-scale arithmetic does not resolve an under-sampled peak: use adaptive quadrature or a refined grid and check the stability of both the normalising integral and the requested functionals. Otherwise normalisation can mask missing mass and produce biased means or quantiles.

Use interior quadrature nodes to avoid divergent quantiles or singular evaluations at $0$ and $1$. If the integral is truncated to $[\varepsilon,1-\varepsilon]$, reducing $\varepsilon$ and checking convergence is important because truncation followed by renormalisation can distort posterior tails. A change to the state scale is another option when uniform-scale quadrature is inefficient. Finally, direct long-lag kernels integrate out unobserved intermediate states before discretisation, avoiding repeated quadrature error as well as repeated message updates.

\begin{propsec}\label{prop:mcbi_complexity}
Let $m$ be the number of retained transitions and $M$ the number of quadrature nodes per state. Dense direct quadrature messages require $O(mM^2)$ operations for a fixed query. With exact endpoints, no interior likelihoods, and directly evaluable long-lag copulae, evaluating and integrating the collapsed bridge density on $M$ nodes costs $O(M)$, assuming each copula and marginal-quantile evaluation has bounded cost at the fixed numerical precision used.
\end{propsec}
\begin{proof}
A discretised forward update has the form
\[
\alpha_i(z_j)=\varphi_i(z_j)\sum_{h=1}^{M}
 w_h\alpha_{i-1}(z_h)c_{i-1,i}(z_h,z_j),\qquad j=1,\ldots,M.
\]
There are $M$ sums of $M$ terms per transition; the backward recursion has the same order. Over $m$ transitions the cost is $O(mM^2)$. In contrast, \eqref{eq:mcbi_exact_bridge_density_u} requires two length-$M$ vectors of copula evaluations and one scalar denominator. Products, weighted integration and cumulative summation each take $O(M)$ work. No intermediate-state grid remains because \eqref{eq:time_copula_density_composition} has already integrated those states out. This proves the stated cost.
\end{proof}

The operation count concerns arithmetic at a chosen grid resolution. Its measured accuracy and wall-clock consequences are assessed separately in Section~\ref{subsec:p1_equal_accuracy}. With long-lag evaluation cost $C_{\rm lag}$, the collapsed cost is $O(MC_{\rm lag}+M)$; kernels obtained through numerical propagation carry that additional cost. Dense grid messages can also be accelerated when their kernels have special structure. The collapse is equally available on the original state scale. It uses $O(M)$ working storage for one marginal. A two-query density evaluated on an $M\times M$ grid costs $O(M^2)$; $Q$ separately evaluated marginal queries cost $O(QM)$ with reusable endpoint transforms and the common endpoint normaliser. Long-lag factors generally change with the query location. Evidence scanning costs $O(|J|)$ for an unsorted evidence set and is separate from these numerical costs. The controlled computations in Section~\ref{subsec:p1_equal_accuracy} examine the numerical consequence of analytical collapse for exact CIR bridges using matched accuracy criteria.

Having obtained a conditional density, the next task is to extract the quantities required by a particular inference or decision problem.

\subsection{Conditional functionals}
\label{subsec:mcbi_functionals}
Once the copula-scale posterior density $\pi_q$ has been normalised, any one-dimensional conditional functional can be computed by quadrature as follows.
\begin{equation}\label{eq:mcbi_conditional_functionals}
\mathbb E\{h(X_q)\mid \mathrm{evidence}\}
=\int_0^1 h\{F_q^{-1}(u)\}\pi_q(u\mid \mathrm{evidence})\,du.
\end{equation}
Quantiles are obtained by inverting the conditional distribution function
\begin{equation}\label{eq:mcbi_conditional_cdf_u}
\Pi_q(u\mid \mathrm{evidence})=\int_0^u \pi_q(z\mid \mathrm{evidence})\,dz.
\end{equation}
This is the form used in the empirical section to compute bridge means, medians, central conditional intervals and the conditional percentile of an observed query value. The calculation is deliberately performed on the copula scale, where the support is fixed and bounded. The transformation back to the original scale is handled at the final step through $F_q^{-1}$.

An advantage of retaining the full conditional distribution is that the same inference output can be used for different downstream decisions. If $a$ denotes an action in a set $\mathcal A$ and $L(a,x)$ is an integrable loss incurred at state $x$, the conditional risk is
\begin{equation}\label{eq:mcbi_conditional_decision_loss}
R(a\mid\mathcal E)
=\int_0^1 L\bigl(a,F_q^{-1}(u)\bigr)\pi_q(u\mid\mathcal E)\,du,
\end{equation}
where $\mathcal E$ denotes the available evidence. Minimising $R(a\mid\mathcal E)$ over an admissible action set is a standard posterior decision rule, and its calculation is supported by the same quadrature used for bridge expectations. The PCBN construction supplies the conditional law in this expression, while the objective and feasible actions are specified by the application. This distinction is useful in finance because estimates of a rate or a quantile alone do not uniquely determine a hedge or funding action.

For example, consider a binary threshold event $B=\{X_q>h\}$, with an intervention that costs $C_F>0$ when the event does not occur and a missed-event cost $C_M>0$ when no intervention is taken. Write $p_{\mathcal E}=\mathbb P(B\mid\mathcal E)$. The two conditional expected losses are $C_F(1-p_{\mathcal E})$ and $C_M p_{\mathcal E}$, respectively. The intervention is preferred exactly when
\begin{equation}\label{eq:mcbi_binary_decision_threshold}
p_{\mathcal E}>\frac{C_F}{C_F+C_M}.
\end{equation}
This elementary criterion shows why a difference in conditional event probabilities can have decision consequences even if the underlying stochastic law and the set of available actions remain unchanged. It also makes the information set explicit, which matters when inference uses observations on both sides of a missing state.

\begin{propsec}\label{prop:mcbi_sde_moments}
For an integrable function $h$ and an exact state $X_s=x$, the process-induced PCBN gives
\begin{equation}\label{eq:pcbn_transition_semigroup}
\int_0^1 h\{F_t^{-1}(u)\}c_{s,t}\{F_s(x),u\}\,du
=\int h(y)p_{s,t}(x,y)\,dy
=\mathbb E\{h(X_t)\mid X_s=x\}.
\end{equation}
For the CIR process, taking $h(y)=y$ and $\Delta=t-s$ gives
\begin{equation}\label{eq:cir_pcbn_conditional_mean}
\int_0^1 F_t^{-1}(u)c_{s,t}\{F_s(x),u\}\,du
=\theta+(x-\theta)e^{-\kappa\Delta}.
\end{equation}
\end{propsec}
\begin{proof}
Substitute $u=F_t(y)$ and use \eqref{eq:transition_density_from_time_copula}. For CIR, the integrating-factor form of the SDE is
\[
X_t=\theta+(X_s-\theta)e^{-\kappa(t-s)}
+\sigma\int_s^t e^{-\kappa(t-r)}\sqrt{X_r}\,dB_r.
\]
The stochastic integral has conditional mean zero, since CIR has finite first moments on finite intervals. Taking the conditional expectation proves \eqref{eq:cir_pcbn_conditional_mean}. Equivalently, the scaled chi-square law has mean $(\nu+a_\Delta\rho x)/a_\Delta=\theta(1-\rho)+\rho x$.
\end{proof}

This identity provides an analytical check for one-sided PCBN quadrature by recovering the conditional mean derived from the It\^o SDE. It does not identify a conditional expectation with an entire random solution path. Nor does the same mean apply to a two-sided bridge, where the future endpoint changes the conditioning distribution.

The CIR process allows these constructions to be evaluated against exact non-Gaussian transitions.

\subsection{CIR implementation}
\label{subsec:mcbi_cir}
For the stationary CIR process, let $F_\infty$ and $f_\infty$ be the invariant Gamma distribution and density, and let $c_\tau^{CIR}$ be the stationary time-copula density of Proposition~\ref{prop:cir_time_copula}. If $s<t<r$ and $X_s=x_s$, $X_r=x_r$ are observed, set $u_s=F_\infty(x_s)$, $u_r=F_\infty(x_r)$ and $u_x=F_\infty(x)$. MCBI gives
\begin{equation}\label{eq:mcbi_cir_bridge_x}
f_{X_t|X_s,X_r}^{CIR}(x|x_s,x_r)=
f_\infty(x)
\frac{c_{t-s}^{CIR}(u_s,u_x)c_{r-t}^{CIR}(u_x,u_r)}{c_{r-s}^{CIR}(u_s,u_r)}.
\end{equation}
The conditional distribution function is
\begin{equation}\label{eq:mcbi_cir_bridge_cdf}
F_{X_t|X_s,X_r}^{CIR}(y|x_s,x_r)=
\int_0^{F_\infty(y)}
\frac{c_{t-s}^{CIR}(u_s,z)c_{r-t}^{CIR}(z,u_r)}{c_{r-s}^{CIR}(u_s,u_r)}\,dz.
\end{equation}
The density is explicit through the CIR edge-copula, but \eqref{eq:mcbi_cir_bridge_cdf} is generally a numerical integral. The numerical section evaluates this object and compares stationary, one-sided and bridge densities. The exact two-endpoint state-scale ratio is independent of the initial marginal law because the stationary margins introduced in the copula representation cancel. Stationarity is needed to interpret the unconditional copula plots, not to derive this state-scale bridge.

\section{Numerical evidence for representation and conditional inference}
\label{sec:numerical_application_cir_short_rate}
The experiments address three linked questions arising from the process-induced construction. We first investigate whether retaining conditioning-value dependence changes conditional assessments even when a simplified model appears satisfactory on average. We then assess the numerical consequences of using Markov separators and long-lag kernels before quadrature. Finally, we examine whether the resulting conditional distributions provide calibrated uncertainty summaries under the specified CIR law and interpretable information about unobserved short rates. This ordering connects the mathematical representation to quantities that can inform decisions without assuming a particular trading strategy or loss function.

\subsection{Conditioning-value dependence and inference accuracy}\label{subsec:numerical_nonsimplified}
\begin{figure}[htbp]
\centering
\includegraphics[width=0.97\textwidth]{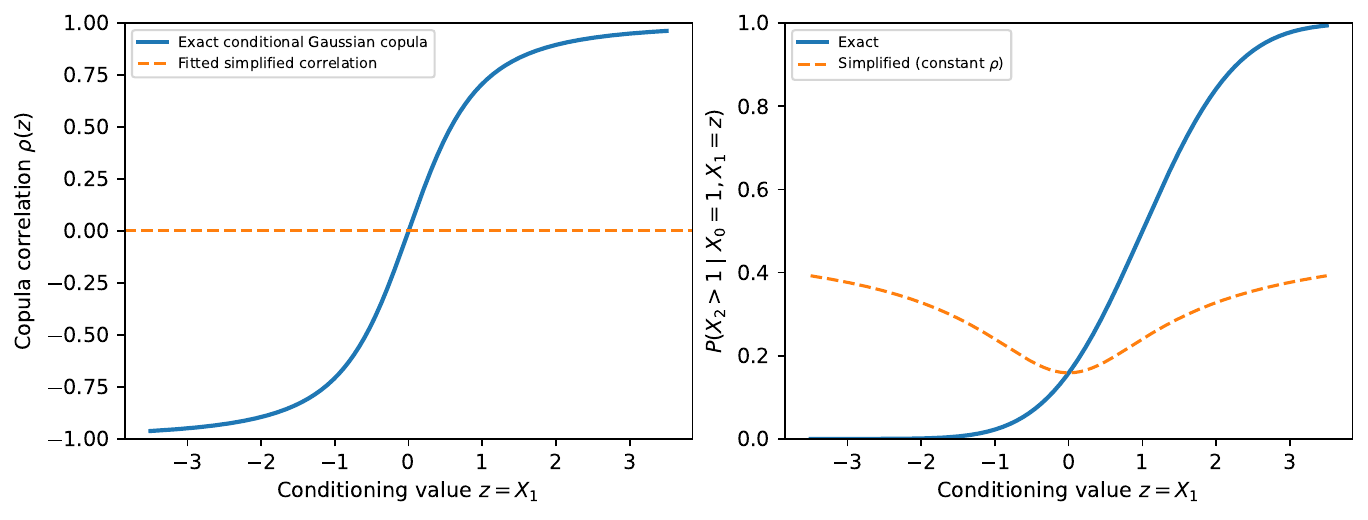}
\caption{Conditional dependence in the second-order example. The left panel shows exact conditional Gaussian-copula correlation $\rho(z)$ and the fitted constant-correlation approximation. The right panel shows the probability $P(X_2>1\mid X_0=1,X_1=z)$ under the exact law and the approximation with correct conditional margins. The differences result only from suppressing conditioning-value dependence in the copula.}\label{fig:nonsimplified_experiment}
\end{figure}

Consider the second-order process in Example~\ref{ex:non_simplified_markov}. Let $X_0,X_1,\varepsilon_2$ be independent standard normal variables and set $X_2=X_1X_0+\varepsilon_2$. Conditional on $X_1=z$, the copula of $(X_0,X_2)$ is Gaussian with correlation
\[
\rho(z)=\frac{z}{\sqrt{1+z^2}}.
\]
The correlation changes both magnitude and sign with the observed conditioning state. The exact conditional law is $X_2\mid X_0=x,X_1=z\sim N(zx,1)$. We compare it with a simplified Gaussian conditional-copula approximation that retains the exact conditional margins but estimates a single constant correlation $r$.
\begin{equation}\label{eq:constant_conditional_copula_approx}
X_2\mid(X_0=x,X_1=z)\ \overset{\mathrm{simplified}}{\sim}\ N\!\left(r\sqrt{1+z^2}\,x,(1-r^2)(1+z^2)\right).
\end{equation}
The constant parameter is fitted on 25,000 independent training triples and assessed on 100,000 independent test triples. Figure~\ref{fig:nonsimplified_experiment} contrasts the exact and simplified conditional dependence and the corresponding probability of the event $X_2>1$ at $X_0=1$. Table~\ref{tab:nonsimplified_validation} evaluates the resulting uncertainty intervals and logarithmic predictive scores.
\begin{table}[htbp]\centering\small
\caption{Out-of-sample conditional 90\% interval coverage and mean improvement in logarithmic predictive density, exact minus fitted simplified model. Conditioning strata are fixed before testing.}\label{tab:nonsimplified_validation}
\begin{tabular}{lrrrr}
\toprule
Conditioning stratum & $n$ & Exact (\%) & Simplified (\%) & Log-score gain \\
\midrule
All triples & 100000 & 90.2 & 90.1 & 0.268 \\
$z\leq-1, X_0\geq1$ & 2497 & 89.3 & 73.4 & 1.080 \\
$|z|\leq0.2, X_0\geq1$ & 2553 & 90.1 & 90.4 & 0.015 \\
$z\geq1, X_0\geq1$ & 2565 & 90.5 & 73.6 & 1.087 \\
\bottomrule
\end{tabular}
\end{table}
These results reveal a distinction that aggregate model evaluation can obscure. The simplified model achieves approximately 90\% coverage overall, yet its conditional coverage falls to 73--74\% in the displayed strong-dependence strata, while the process-consistent intervals remain close to their nominal level. The discrepancies arise from the conditional copula, because the conditional margins have been held fixed. In addition, the true sign of association reverses with $z$, whereas a single fitted $r$ cannot follow this reversal.

For a decision maker using a tail probability to trigger an intervention, an apparently calibrated unconditional summary is therefore insufficient. A decision rule based on $\mathbb P(X_2>1\mid X_0=1,X_1=z)$ may change as the conditioning state changes, even when its marginal thresholds and losses remain fixed. The example establishes the value of preserving the process-induced conditional dependence at the states relevant to the decision. It also motivates the later distinction between aggregate model diagnostics and conditional probability accuracy.
The preceding experiment concerns the fidelity of the conditional law. We next examine the numerical work required to compute that law when intermediate states are unobserved.

\subsection{Computational consequence of Markov collapse}\label{subsec:p1_equal_accuracy}
Accurate conditional distributions must also be computable at the required resolution. This becomes challenging if a long interval is represented by many sharply concentrated short-step kernels. The inference problem is particularly transparent for CIR, whose exact transition law gives an independent reference for a midpoint bridge. We compare dense forward--backward quadrature through $m$ transitions with analytically collapsed calculations on the copula and state scales. The collapsed methods share stationary-quantile nodes, which isolates the benefit of eliminating intermediate states from that of changing coordinates.

\begin{figure}[htbp]
\centering
\includegraphics[width=\textwidth]{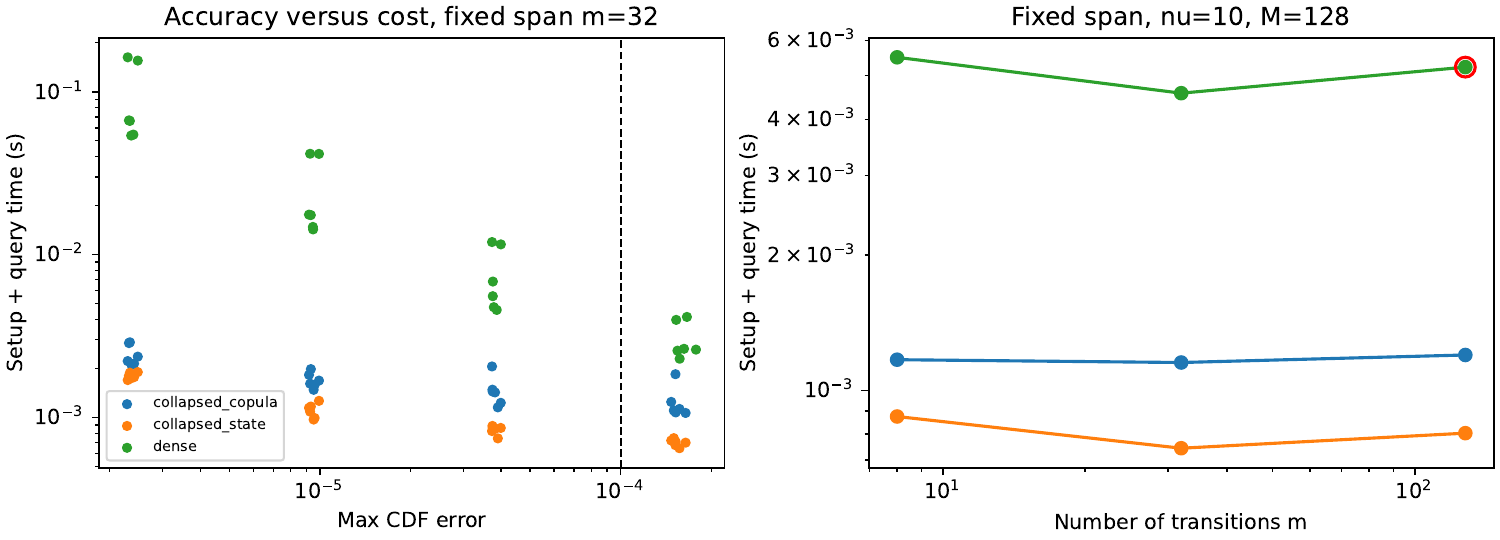}
\caption{Accuracy--cost experiment. The left panel plots evaluated CDF error against one-run cold setup-plus-query time at fixed $T=1.5$ years and $m=32$ across shapes, endpoint pairs and quadrature sizes; the vertical line is the CDF error criterion, while acceptance additionally requires the mass and quantile thresholds. The right panel reports timing for $\nu=10$, endpoints at stationary quantiles $(0.2,0.8)$, fixed $T=1.5$ years, $M=128$; red rings indicate failures of the full acceptance rule. The one-run CPU timings describe the recorded implementations and machine.}
\label{fig:p1_equal_accuracy}
\end{figure}

The design varies the stationary CIR shape $\nu\in\{2,10,80.2\}$, endpoint quantiles, $m\in\{8,32,128\}$ and the quadrature size $M\in\{64,128,256,512\}$ under fixed- and increasing-span settings. The acceptance rule requires controlled normalisation, central-quantile and evaluated-CDF errors. Using the original 33-probe CDF criterion, both collapsed implementations satisfy the requirements in all 36 scenarios and the tested dense quadrature implementation satisfies them in 25. Table~\ref{tab:p1_equal_accuracy} provides a representative fixed-span case. Figure~\ref{fig:p1_equal_accuracy} relates the attained accuracy to computational cost across the tested scenarios.
\begin{table}[htbp]
\centering
\scriptsize
\caption{Representative equal-accuracy comparison for $\nu=10$, fixed span and endpoint stationary quantiles $(0.2,0.8)$. $\Delta q$ is the largest error among the 5th, 50th and 95th percentiles in basis points, $Z$ is raw model-normalised probability mass, and time is the median of seven cold setup-plus-query evaluations. Superscript $\dagger$ denotes failure of the acceptance rule at the largest tested resolution.}
\label{tab:p1_equal_accuracy}
\begin{tabular}{rllrrrr}
\toprule
$m$ & Method & $M$ & $E_{33}$ & $\Delta q$ (bp) & $|Z-1|$ & Time (ms) \\
\midrule
8 & Dense messages & 128 & 3.9e-05 & 0.073 & 1.1e-06 & 5.24 \\
8 & Copula collapse & 128 & 3.9e-05 & 0.0731 & 2.2e-07 & 1.20 \\
8 & State collapse & 128 & 3.9e-05 & 0.0731 & 2.2e-07 & 0.79 \\
\addlinespace
32 & Dense messages & 128 & 3.9e-05 & 0.0725 & 7.3e-06 & 4.31 \\
32 & Copula collapse & 128 & 3.9e-05 & 0.0731 & 2.2e-07 & 1.19 \\
32 & State collapse & 128 & 3.9e-05 & 0.0731 & 2.2e-07 & 0.75 \\
\addlinespace
128 & Dense messages & 512$^\dagger$ & 0.74 & 1.66e+03 & 3 & 53.77 \\
128 & Copula collapse & 128 & 3.9e-05 & 0.0731 & 2.2e-07 & 1.31 \\
128 & State collapse & 128 & 3.9e-05 & 0.0731 & 2.2e-07 & 0.83 \\
\bottomrule
\end{tabular}

\end{table}
The central comparison is between an operation performed before discretisation and repeated numerical integration over intermediate states. For a single exact bridge query with directly evaluable long-lag factors, the analytical cost decreases from $O(mM^2)$ for dense messages to $O(M)$ at a fixed resolution. In the representative case, the collapsed calculations satisfy the selected tolerances at $M=128$ even when the dense $m=128$ implementation remains unresolved at its largest tested grid. The same advantage arises in state coordinates, confirming that it is the Markov collapse rather than the uniform transformation that matters.

For downstream risk assessment, speed is useful only when the calculated event probabilities and quantiles have adequate numerical accuracy. Thus an implementation should select its resolution against probability-based tolerances rather than compare wall-clock times at arbitrarily equal $M$. The observed failures in heavily partitioned intervals motivate the direct diagnostic of short-step transition operators developed next.

\subsubsection{Accuracy sensitivity and discrete transition operators}\label{subsec:refined_p1_numerical}
A CDF discrepancy evaluated at finitely many arguments may overlook local errors, especially near tails used in risk limits. We therefore supplement the original 33-point evaluation with a larger probe set combining 81 central-interval nodes and 49 stationary-quantile tail nodes, with duplicates removed. An independently integrated state-scale bridge provides the reference. Writing $\mathcal X$ for the resulting probes, the evaluated error is
\begin{equation}\label{eq:p1_expanded_cdf_error}
 E_{\mathcal X}(\widehat F)=\max_{x\in\mathcal X}\lvert \widehat F(x)-F_{\mathrm{ref}}(x)\rvert.
\end{equation}
This measures accuracy on the stated set rather than assuming a global supremum bound.

The dense-message baseline discretises each adjacent transition on the stationary-uniform scale. Its matrix and maximum row-mass defect are
\begin{equation}\label{eq:p1_discrete_kernel}
 K_h^{(M)}(i,j)=w_j c_h(u_i,u_j),\qquad
 \delta_M(h)=\max_{1\leq i\leq M}\left|\sum_{j=1}^M K_h^{(M)}(i,j)-1\right|.
\end{equation}
where $w_j$ are quadrature weights. The exact kernel preserves total transition mass, but a finite quadrature may fail to resolve very concentrated short-lag densities. That error can accumulate through repeated propagation even if the final bridge density is subsequently normalised.

\begin{figure}[htbp]
\centering
\includegraphics[width=\textwidth]{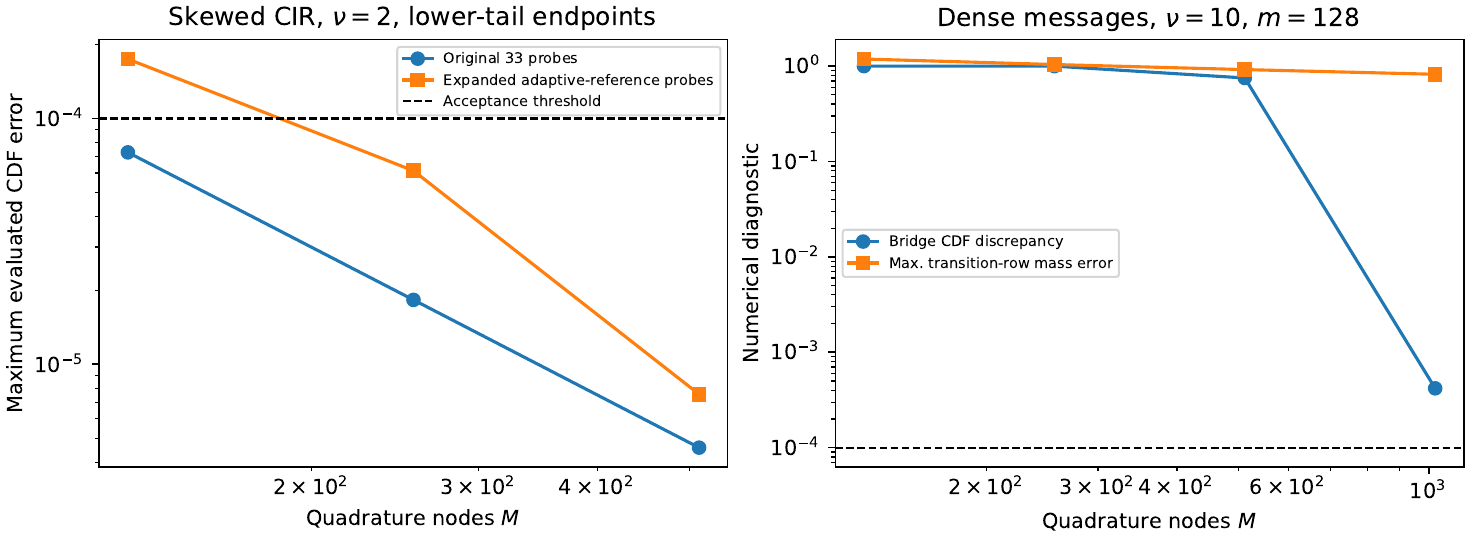}
\caption{Targeted numerical stress tests for the P1 quadrature experiment. The left panel compares the original 33-probe CDF criterion with an expanded adaptively checked grid for a low-shape, extreme-endpoint CIR bridge. The right panel displays the expanded bridge CDF discrepancy and short-lag transition-kernel row-mass defect for dense messages in the fixed-span $m=128$, $\nu=10$ case. The horizontal dashed line shows $10^{-4}$; the row-mass defect uses a separate numerical scale on the same axis for diagnostic comparison, not an acceptance rule at that threshold. The plotted CDF maxima are evaluated on finite probe sets.}
\label{fig:p1_refinement}
\end{figure}

For the targeted $\nu=10$, $m=128$ fixed-span case, the maximum row-mass defects are 1.187, 1.040, 0.920 and 0.821 at $M=128,256,512,1024$. At the largest grid the bridge CDF discrepancy improves to approximately $4.19\times10^{-4}$, but remains above the specified $10^{-4}$ threshold. A separate low-shape, extreme-endpoint case at $\nu=2$ illustrates sensitivity to where accuracy is evaluated. Its $M=128$ collapsed quadrature has an original 33-probe error of approximately $7.3\times10^{-5}$ and an expanded-probe error of $1.75\times10^{-4}$. Figures and results in Figure~\ref{fig:p1_refinement} and Table~\ref{tab:p1_refinement} record these diagnostics.
\begin{table}[htbp]
\centering\scriptsize
\caption{Sensitivity of bridge CDF error to the evaluation set. $E_{33}$ is the original sparse-probe discrepancy and $E_{\rm expanded}$ uses the enlarged, adaptively checked probe grid. All rows use exact endpoint states and stationary-quantile quadrature nodes, except that the independent reference is evaluated directly in the state scale. Values have been rounded only for display.}
\label{tab:p1_refinement}
\begin{tabular}{rrrrrrr}
\toprule
$\nu$ & $m$ & $M$ & Method & $E_{33}$ & $E_{\rm expanded}$ & $|Z_M-1|$ \\
\midrule
2 & 32 & 128 & Dense & 7.3e-05 & 0.00017 & 6.4e-13 \\
2 & 32 & 128 & Collapsed & 7.3e-05 & 0.00017 & 1e-14 \\
2 & 32 & 256 & Dense & 1.8e-05 & 6.1e-05 & 4.5e-14 \\
2 & 32 & 256 & Collapsed & 1.8e-05 & 6.1e-05 & 1.3e-15 \\
2 & 32 & 512 & Dense & 4.6e-06 & 7.6e-06 & 2.2e-13 \\
2 & 32 & 512 & Collapsed & 4.6e-06 & 7.6e-06 & 2.4e-15 \\
10 & 128 & 128 & Dense & 0.99 & 1 & 9.2e+09 \\
10 & 128 & 128 & Collapsed & 3.9e-05 & 3.9e-05 & 2.2e-07 \\
10 & 128 & 256 & Dense & 0.99 & 1 & 7.8e+04 \\
10 & 128 & 256 & Collapsed & 9.6e-06 & 9.7e-06 & 3.7e-08 \\
10 & 128 & 512 & Dense & 0.74 & 0.75 & 3 \\
10 & 128 & 512 & Collapsed & 2.4e-06 & 2.4e-06 & 6.4e-09 \\
\bottomrule
\end{tabular}

\end{table}
These tests turn an implementation issue into an inference criterion. A bridge density that has been renormalised can still assign inaccurate probability to a region that determines a threshold assessment. The appropriate safeguard is to check raw mass, tail and quantile accuracy and, for numerically propagated kernels, transition-operator consistency. When exact long-lag transitions are available, eliminating intermediate states before quadrature avoids an important source of this discretisation error.
\subsection{Conditional reconstruction under the specified CIR law}\label{app:masked_cir_validation}
\begin{figure}[htbp]\centering
\includegraphics[width=0.82\textwidth]{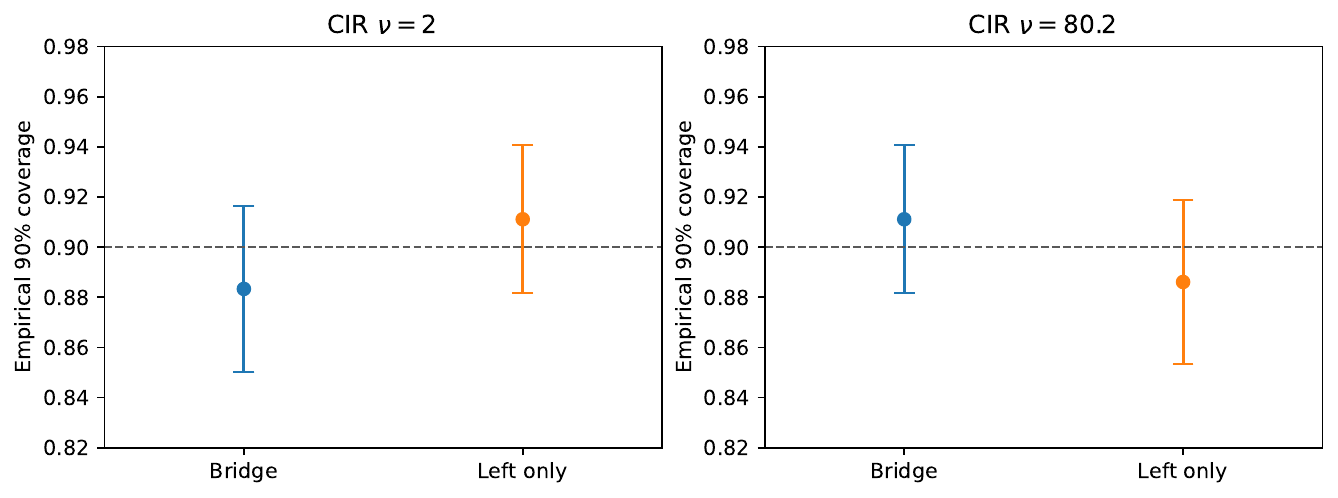}
\caption{Central 90\% interval coverage and normal-approximation 95\% Monte Carlo intervals for independent CIR triplets. The dashed line marks nominal 90\% coverage.}
\label{fig:cir_masked_validation}
\end{figure}

The computational tests verify numerical consistency with a reference law. We next evaluate the reconstructed distributions at independently generated hidden states. For each of $\nu=2$ and $\nu=80.2$, we simulate 360 independent stationary CIR triplets at times $0$, $0.75$ and $1.5$ years. The model parameters are known, with $\kappa=0.8$, $\theta=0.05$ and $\sigma=(4\kappa\theta/\nu)^{1/2}$. We mask the middle state and compare its two-endpoint bridge distribution with the one-sided distribution using only the left endpoint. The bridge CDF is
\begin{equation}\label{eq:validation_cir_bridge_cdf}
F_{t\mid 0,T}(y\mid x_0,x_T)=\frac{\int_0^y p_t(v\mid x_0)p_{T-t}(x_T\mid v)\,dv}{p_T(x_T\mid x_0)},\qquad 0<t<T.
\end{equation}
The numerical evaluation uses 2049 stationary-quantile Gauss--Legendre nodes, with separate checks of central-quantile stability. Table~\ref{tab:cir_masked_validation} reports 90\% interval coverage, width and mean negative log density at the hidden state. Figure~\ref{fig:cir_masked_validation} displays coverage with Monte Carlo uncertainty.
\begin{table}[htbp]\centering\small
\caption{Independent masked-state CIR experiments with known parameters (360 triplets per regime). Width is in rate basis points; the final column is mean negative log density at the hidden state.}
\label{tab:cir_masked_validation}
\begin{tabular}{llrrr}
\toprule
Shape $\nu$ & Conditioning & Coverage (SE), \% & Width (bp) & Mean neg. log score \\
\midrule
2 & Two endpoints & 88.3 (1.7) & 1076.8 & -2.253 \\
2 & Left only & 91.1 (1.5) & 1222.6 & -2.137 \\
80.2 & Two endpoints & 91.1 (1.5) & 189.8 & -3.752 \\
80.2 & Left only & 88.6 (1.7) & 215.6 & -3.601 \\
\bottomrule
\end{tabular}
\end{table}
Both CIR regimes produce two-endpoint coverage compatible with the nominal 90\% level at the simulated sample size. Conditioning on the later endpoint also narrows the mean interval from 1222.6 to 1076.8 basis points in the strongly skewed $\nu=2$ regime and from 215.6 to 189.8 basis points at $\nu=80.2$, while improving the mean logarithmic score. This demonstrates the expected statistical benefit of observing both boundaries when reconstructing an omitted state. For a retrospective decision involving a missing historical rate, a narrower calibrated interval can reduce uncertainty about an exposure or breach. The result is a controlled model-correct validation of the reconstruction procedure, and the next example examines what can be learned from an actual series using a fitted transition law.
The simulation results evaluate reconstruction under a known process law. We now turn to an observed yield series to illustrate the corresponding estimation and diagnostic steps.

\subsection{Observed short-rate data and calibration}\label{app:cir_empirical_diagnostics}
We fit CIR to a frozen series of 1123 daily observations of the three-month constant-maturity US Treasury yield (DGS3MO). The rates are expressed in decimal units and the irregular calendar lags use ACT/365.25. Five derivative-free starts of the conditional transition-likelihood optimisation converge to the same parameter estimates. Table~\ref{tab:numerical_cir_estimates_final} reports the estimates and diagnostics. The likelihood conditions on the initial observation, while the stationary Gamma distribution supplies the copula coordinates used below.
\begin{table}[htbp]
\centering
\caption{Conditional-transition MLE and transition diagnostics for the frozen DGS3MO sample. Rates are in decimal units and time in years.}
\label{tab:numerical_cir_estimates_final}
\begin{tabular}{lr}
\toprule
Quantity & Estimate \\
\midrule
$\widehat\kappa$ (year$^{-1}$) & 0.492518 \\
$\widehat\theta$ (decimal rate) & 0.058476 \\
$\widehat\sigma$ (rate$^{1/2}$ year$^{-1/2}$) & 0.037900 \\
$\nu=4\kappa\theta/\sigma^2$ & 80.200 \\
Feller ratio $2\kappa\theta/\sigma^2$ & 40.100 \\
\midrule
Conditional log-likelihood & 7125.885 \\
Observations (transitions) & 1123 (1122) \\
Sample & 2022-01-03 to 2026-07-01 \\
ACT/365.25; no stationary initial likelihood & Yes \\
5 converged derivative-free optimizations & Yes \\
Transition-PIT KS statistic (descriptive) & 0.2149 \\
Transition-PIT mean / median & 0.4784 / 0.4812 \\
\bottomrule
\end{tabular}

\end{table}

\begin{figure}[htbp]
\centering
\includegraphics[width=0.94\textwidth]{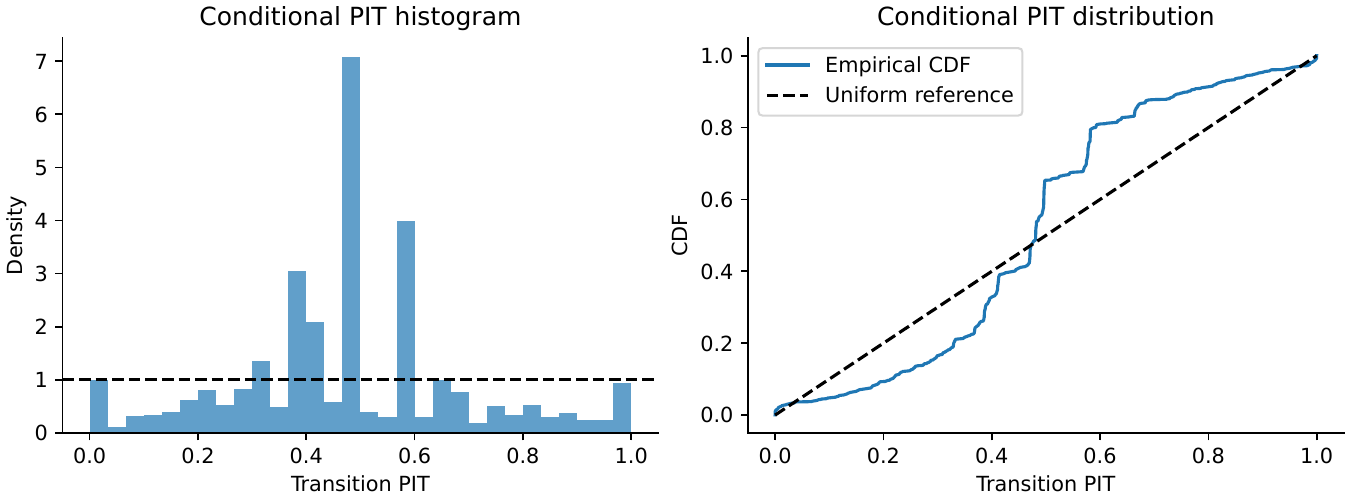}
\caption{Transition-PIT histogram and empirical distribution function for the fitted CIR transition law on the frozen DGS3MO sample.}
\label{fig:numerical_transition_pit}
\end{figure}

Transition probability integral transforms assess the agreement between observed daily movements and the fitted conditional transition law. Figure~\ref{fig:numerical_transition_pit} shows a clear departure from uniformity, with descriptive Kolmogorov--Smirnov discrepancy $D=0.2149$ and mean/median $0.4784/0.4812$. These diagnostics identify an important separation between the exact conditional calculations permitted by a chosen law and how accurately that law describes the observed sample.

For a decision based on estimated rate-threshold probabilities, transition calibration matters because systematic errors in conditional probabilities can propagate directly into missed-event and false-alarm costs. We therefore treat the forthcoming calculations as model-conditional reconstructions under the stated CIR specification. Their value here is that the graph, conditional factors and inference outputs can all be inspected coherently on an observed example, with fit assessed transparently rather than inferred from the apparent precision of a reconstructed curve.

\subsubsection{Gaussian transition benchmark}\label{app:gaussian_pit_robustness}
A Gaussian Ornstein--Uhlenbeck/Vasicek transition law offers a simple process-induced alternative on the same observation lattice. Exact Gaussian-transition maximum likelihood yields $\widehat\kappa=0.96814$, $\widehat\theta=0.050101$ and $\widehat\sigma=0.0055541$, with conditional log-likelihood $7408.775$. Its PIT discrepancy, $D=0.1711$, is smaller than the CIR value but remains visibly nonuniform. Thus the particular CIR choice affects empirical adequacy, while the process-induced construction itself continues to apply when the underlying transition law changes. For an operational rate-risk model, the evidence points toward further calibration and model selection before applying a probability threshold as a decision rule.

The comparison of transition models concerns empirical adequacy. We next separate that modelling choice from the graphical structure and conditioning task used in the reconstruction.

\subsubsection{Process and graph specification}
\begin{table}[htbp]
\centering
\caption{Specification and interpretation of the CIR-induced PCBN illustration.}
\label{tab:numerical_pcbn_criteria}
\begin{tabular}{p{0.23\textwidth}p{0.68\textwidth}}
\toprule
Component & Specification \\
\midrule
Observed variable & DGS3MO yield in decimal rate units; a short-maturity proxy. \\
Latent-law benchmark & Time-homogeneous CIR process with fixed displayed parameters. \\
Graph and margins & First-order chronological chain; stationary Gamma margins for copula coordinates. \\
Edge factors & CIR transition density divided by the arrival marginal density, evaluated at actual time lags. \\
Conditioning evidence & Two exact endpoint rates; interior observations excluded from the evidence. \\
Target and computation & Missing-state distribution, mean and quantiles; direct long-lag bridge and deterministic quadrature. \\
Interpretation & In-sample model-based interpolation; excludes parameter uncertainty. \\
Validation scope & Supplied PIT diagnostics assess fit; independent integration checks assess this numerical bridge. \\
\bottomrule
\end{tabular}

\end{table}
Table~\ref{tab:numerical_pcbn_criteria} identifies the roles of the stochastic-process law, observation lattice and evidence. The process determines the graph and copula factors; the inference stage then evaluates the desired conditional marginal or joint event. This separation is useful because a revised transition model can be inserted without redefining the decision-relevant query or loss functional.
\FloatBarrier

With the transition law, graph and evidence specified, the next step is to reconstruct the missing rates and evaluate their conditional event probabilities.

\subsection{Endpoint conditioning and threshold-based assessment}\label{app:cir_bridge_details}
Table~\ref{tab:numerical_bridge_window} reports the two observed endpoints used to reconstruct 7 November 2025 and 9 March 2026, together with the two interior observations withheld from conditioning. Table~\ref{tab:numerical_bridge_summary_final} summarizes both bridge distributions under the full-precision fitted CIR law.
\begin{table}[htbp]
\centering
\caption{Reconstruction window from the frozen DGS3MO sample. $u_i=F_\infty(x_i)$ is computed using the full-precision fitted parameters.}
\label{tab:numerical_bridge_window}
\begin{tabular}{llrr}
\toprule
Role & Date & Rate & $F_\infty(x_i)$ \\
\midrule
Left endpoint $s$ & 2025-07-16 & 4.410\% & 0.04919 \\
First query $q_1$ & 2025-11-07 & 3.920\% & 0.01017 \\
Second query $q_2$ & 2026-03-09 & 3.710\% & 0.00435 \\
Right endpoint $r$ & 2026-07-01 & 3.850\% & 0.00776 \\
\bottomrule
\end{tabular}

\end{table}
\begin{table}[htbp]
\centering
\caption{Bridge summaries at both interior query dates using the full-precision MLE and ACT/365.25 increments.}
\label{tab:numerical_bridge_summary_final}
\begin{tabular}{lrr}
\toprule
Quantity & $q_1$: 7 Nov 2025 & $q_2$: 9 Mar 2026 \\
\midrule
Observed rate & 3.920\% & 3.710\% \\
Bridge mean & 4.275\% & 4.082\% \\
Bridge 5\% quantile & 3.705\% & 3.525\% \\
Bridge median & 4.268\% & 4.074\% \\
Bridge 95\% quantile & 4.871\% & 4.664\% \\
Observed bridge percentile & 15.81\% & 14.07\% \\
\bottomrule
\end{tabular}

\end{table}
\begin{figure}[htbp]
\centering
\includegraphics[width=0.88\textwidth]{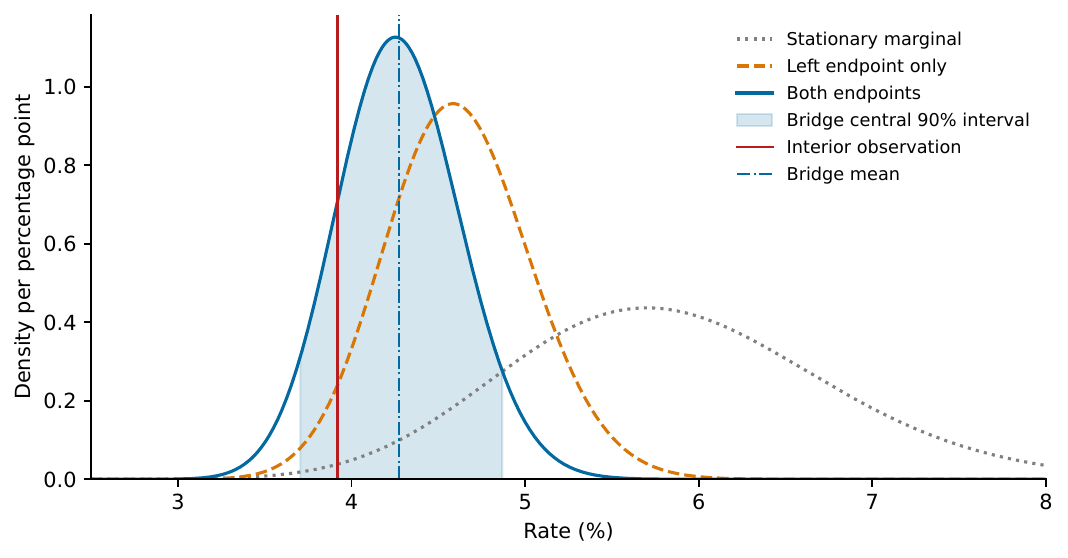}
\caption{Reconstruction at 7 November 2025 displaying the stationary marginal, distribution given the left endpoint, and bridge given both endpoints. Shading marks the central 90\% bridge interval. Densities are per percentage point and all curves use the same fitted CIR parameters.}
\label{fig:numerical_bridge_density}
\end{figure}

The information set changes the reconstruction materially. At 7 November 2025, the left-endpoint-only mean is $4.615\%$, compared with a two-endpoint bridge mean of $4.275\%$. At 9 March 2026 the respective means are $4.802\%$ and $4.082\%$. Figure~\ref{fig:numerical_bridge_density} shows how the later boundary observation shifts and concentrates the conditional law. Since this later endpoint occurs on 1 July 2026, the two-endpoint result is a retrospective reconstruction. The one-sided distribution instead describes the model uncertainty using the initial July 2025 observation alone.

A decision maker reviewing a historical funding contingency may need a probability of having exceeded a prespecified rate threshold rather than only a posterior mean. For $h>0$, the bridge exceedance probability is
\begin{equation}\label{eq:decision_threshold_bridge_probability}
Q_q(h\mid x_s,x_r)=\mathbb P(X_q>h\mid X_s=x_s,X_r=x_r)
=\int_h^\infty \frac{p_{q-s}(x_s,x)p_{r-q}(x,x_r)}{p_{r-s}(x_s,x_r)}\,dx.
\end{equation}
Its one-sided analogue conditions only on $X_s=x_s$. Table~\ref{tab:decision_thresholds_cir} reports both at an illustrative $h=4.5\%$, computed by adaptive state-scale quadrature from the same full-precision fitted parameters.
\begin{table}[htbp]
\centering\small
\caption{Illustrative rate-threshold probabilities under the fitted CIR law. $Q_{\mathrm{left}}$ uses the left observation only and $Q_{\mathrm{bridge}}$ additionally conditions on the right endpoint. The latter is an ex post reconstruction statistic, whereas the former corresponds to information available at the left date.}
\label{tab:decision_thresholds_cir}
\begin{tabular}{lrrr}
\toprule
Query date & $Q_{\mathrm{left}}(4.5\%)$ & $Q_{\mathrm{bridge}}(4.5\%)$ & Difference (pp) \\
\midrule
7 November 2025 & 60.0\% & 25.9\% & $-34.1$ \\
9 March 2026 & 69.5\% & 11.5\% & $-58.0$ \\
\bottomrule
\end{tabular}

\end{table}

For the first hidden date, adding the later endpoint changes the estimated exceedance probability from $60.0\%$ to $25.9\%$. For the second date it changes from $69.5\%$ to $11.5\%$. These differences alter a binary classification based on the $50\%$ cutoff arising from equal false-alarm and missed-event costs in \eqref{eq:mcbi_binary_decision_threshold}. The model would flag both dates from the left-endpoint information alone, but neither under the retrospectively reconstructed bridge. This is a precise example of how additional observations can change a conditional decision assessment without changing the underlying action threshold.

Probabilities of threshold crossing are not the only relevant output. When the magnitude of a breach matters, the same bridge yields the expected excess
\begin{equation}\label{eq:decision_expected_excess}
\mathbb E\bigl[(X_q-h)_+\mid X_s=x_s,X_r=x_r\bigr]
=\int_h^\infty Q_q(y\mid x_s,x_r)\,dy,
\end{equation}
which may be paired with an externally specified cost per unit of rate exceedance. These examples require an explicit information set and a chosen loss function, but no additional inference method. They describe assessment of the historical rate path. An ex-ante funding or hedging action would instead use the observations actually available at the decision time and, for traded instruments, an appropriate market and pricing specification.
\FloatBarrier

Single-date reconstructions do not determine the probability of events involving several missing dates. We therefore extend the conditional assessment from a marginal bridge to a joint law.

\subsection{Joint conditional distributions and horizon dependence}\label{subsec:numerical_copula_densities_final}
\begin{figure}[htbp]
\centering
\includegraphics[width=0.96\textwidth]{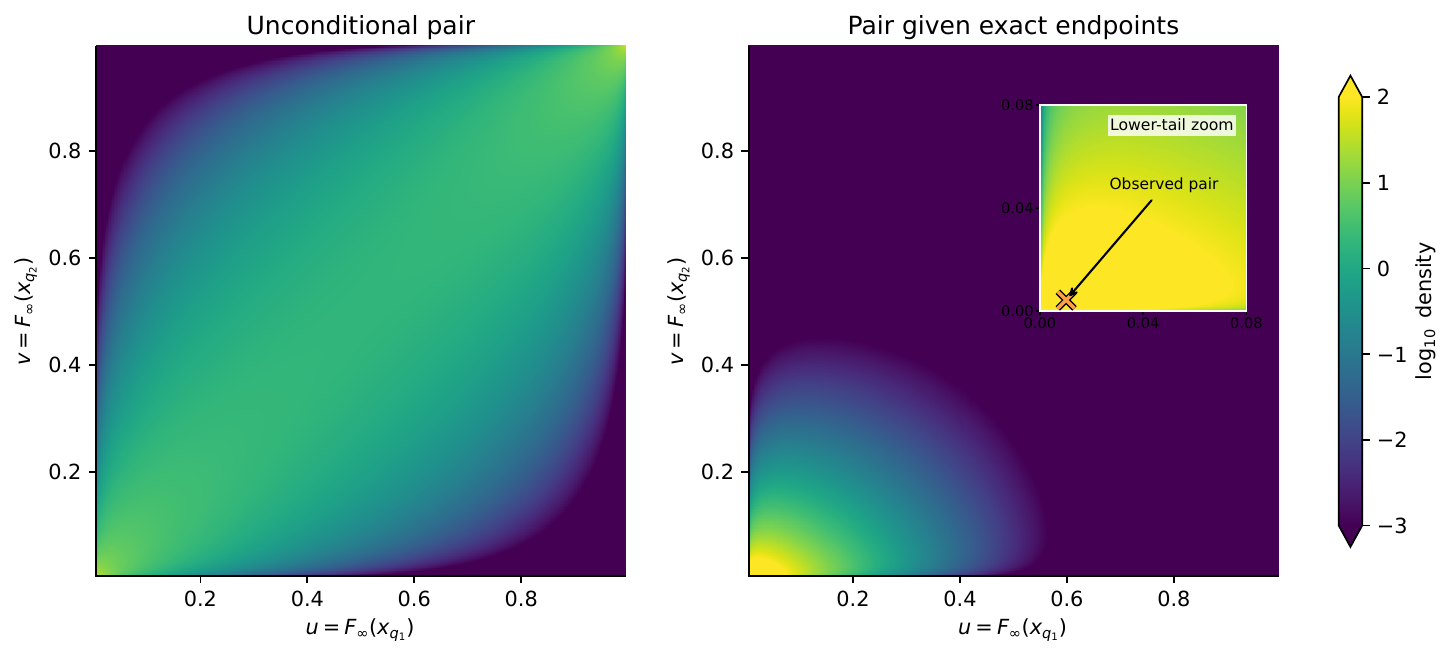}
\caption{Stationary CIR pair-copula density (left) and endpoint-conditioned joint bridge density in the original stationary-uniform coordinates (right). The full panels use a common $\log_{10}$ density scale saturated outside $[-3,2]$ and a $350\times350$ grid on $[0.005,0.995]^2$. The withheld interior observation has $(u,v)=(0.01017,0.00435)$, so its second coordinate lies below the full-panel display range. The lower-tail inset shows the observed pair at its actual coordinates and uses the same colour normalization. The pair is used for comparison only and is not conditioning evidence.}
\label{fig:numerical_unconditional_conditioned_pair}
\end{figure}

A decision involving two missing dates requires their joint conditional distribution, since marginal probabilities do not determine the likelihood of repeated events. In stationary-uniform coordinates, the CIR joint bridge density of the two interior states is
\begin{equation}\label{eq:numerical_conditioned_pair_density_final}
\pi_{q_1,q_2}(u,v|u_s,u_r)=
\frac{c_{s,q_1}^{CIR}(u_s,u)c_{q_1,q_2}^{CIR}(u,v)c_{q_2,r}^{CIR}(v,u_r)}{c_{s,r}^{CIR}(u_s,u_r)}.
\end{equation}
Figure~\ref{fig:numerical_unconditional_conditioned_pair} contrasts this density with the unconditional stationary time-copula using the same logarithmic density scale. The exact endpoints lie below the fitted long-run level and reweight the joint law toward low stationary-uniform coordinates. The density in the right panel is expressed in the original stationary-uniform coordinates and therefore includes posterior marginal shifts as well as dependence. A conditional copula with uniform posterior margins is obtained through \eqref{eq:posterior_copula_transform}.

The withheld observations have stationary coordinates $(u_{q_1},u_{q_2})\simeq(0.01017,0.00435)$. The second coordinate is just below the lower edge of the full-panel plotting window. The inset in Figure~\ref{fig:numerical_unconditional_conditioned_pair} magnifies the lower tail and displays the actual observed pair at its unchanged coordinates. Neither interior observation is conditioning evidence. The position is consistent with the low-rate region favoured by the endpoint-conditioned density, but the relevant evidence for a threshold or exposure is the integrated probability of the corresponding event, rather than the visual height of a density at one point.

For example, the probability of exceeding a threshold at both interior dates is
\begin{equation}\label{eq:two_query_threshold_event}
\mathbb P(X_{q_1}>h,X_{q_2}>h\mid x_s,x_r)
=\int_{F_\infty(h)}^1\!\int_{F_\infty(h)}^1
\pi_{q_1,q_2}(u,v\mid u_s,u_r)\,dv\,du.
\end{equation}
At $h=4.5\%$, independent adaptive integrations in the two possible orders give $\mathbb P(X_{q_1}>h,X_{q_2}>h\mid x_s,x_r)\simeq 0.0653$. Multiplying the two marginal bridge probabilities in Table~\ref{tab:decision_thresholds_cir} would instead give $0.0299$. Thus imposing conditional independence between the two reconstructed dates would underestimate this particular joint event probability by more than a factor of two under the fitted CIR law. A decision or risk rule concerned with two distinct breaches therefore requires the joint bridge, whereas separate marginal bridges suffice for single-date thresholds. The calculation refers to these two dates, not to the duration or maximum of a continuous-time exceedance episode.

\begin{figure}[htbp]
\centering
\includegraphics[width=0.98\textwidth]{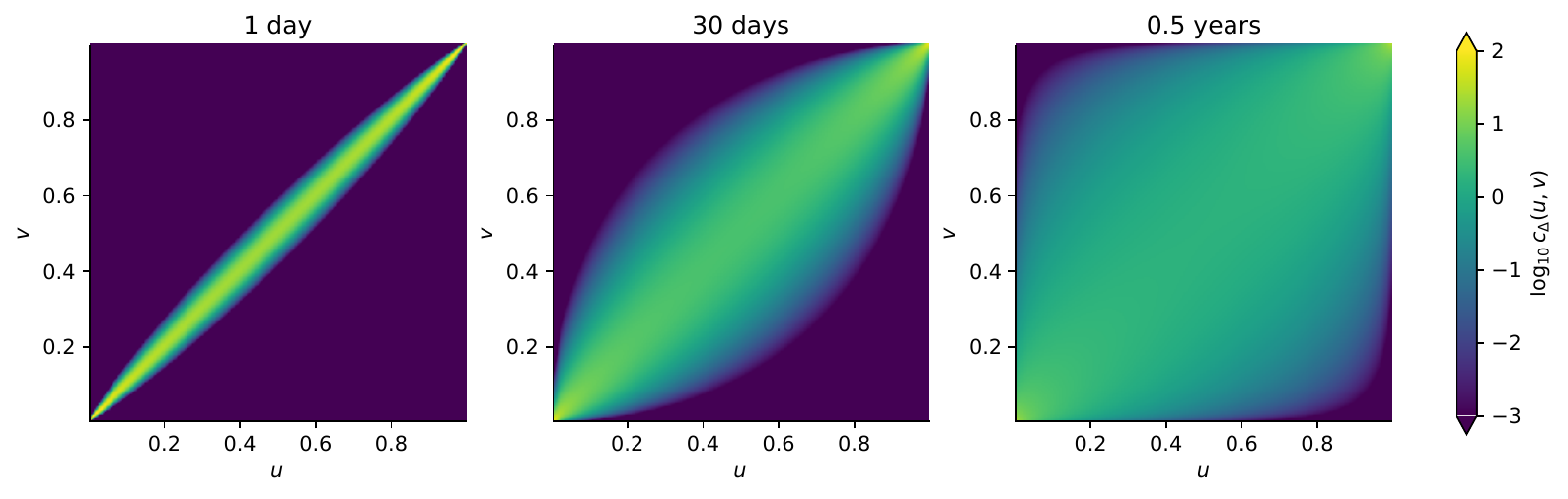}
\caption{Stationary CIR copula at lags $1/365.25$, $30/365.25$ and $0.5$ years. All panels share a $\log_{10}$ density scale saturated outside $[-3,2]$ and use $350$ nodes per axis on $[0.005,0.995]^2$. The displays illustrate temporal persistence, with quadrature accuracy assessed separately.}
\label{fig:numerical_unconditional_multilag}
\end{figure}

The horizon comparison in Figure~\ref{fig:numerical_unconditional_multilag} explains the temporal mechanism behind this distinction. Short-lag stationary CIR copulae concentrate near the diagonal, while the dependence becomes more diffuse over longer lags. The persistence inherited from the process law influences multi-date tail probabilities and also explains why short-step quadrature may be demanding.

\begin{figure}[htbp]
\centering
\includegraphics[width=0.64\textwidth]{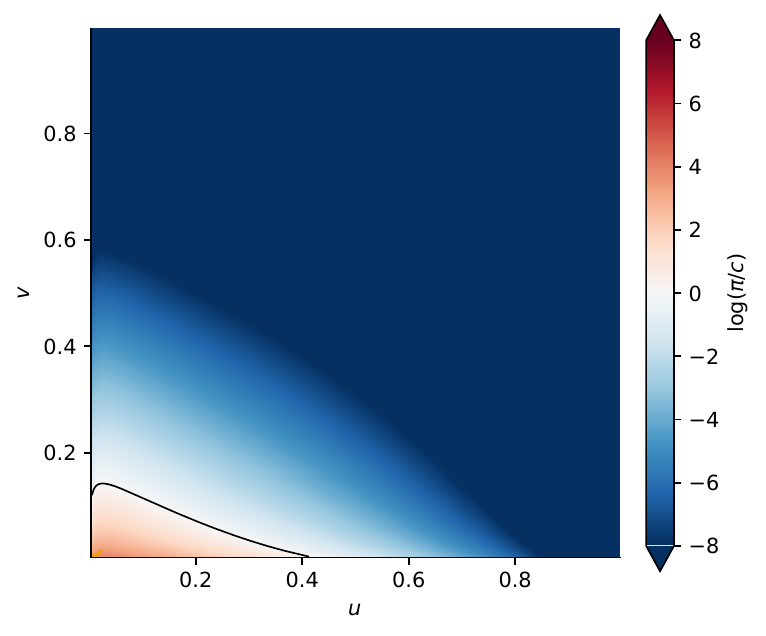}
\caption{Natural log-density ratio for the joint bridge and its stationary reference. The diverging scale is centred at zero and saturated outside $[-8,8]$; the black contour denotes zero. The withheld interior pair lies below the plotted vertical range. The grid and model inputs match Figure~\ref{fig:numerical_unconditional_conditioned_pair}.}
\label{fig:numerical_conditioning_log_ratio}
\end{figure}

The endpoint reweighting can be decomposed further. Cancelling the interior pair factor gives
\begin{equation}\label{eq:additive_bridge_tilt}
\log\frac{\pi_{q_1,q_2}(u,v|u_s,u_r)}{c_{q_1,q_2}(u,v)}
=\log c_{s,q_1}(u_s,u)+\log c_{q_2,r}(v,u_r)-\log c_{s,r}(u_s,u_r),
\end{equation}
where all factors are positive. The two boundary terms explain the redistribution of density over the original copula coordinates, as illustrated in Figure~\ref{fig:numerical_conditioning_log_ratio}. The log-ratio is a local comparison of densities, while decisions about regions of the state space require integration.

Together, these results demonstrate how the process-induced PCBN moves from a specified stochastic law to conditional marginals, joint events and loss-relevant functionals. For a historical assessment, later observations can sharpen the reconstruction and change which threshold events appear likely. For forward-looking use, comparable quantities would be computed under the information available at the decision date, with the transition specification calibrated to that use. The graphical inference structure remains the same, while the chosen evidence, model and decision objective determine the practical interpretation.
\FloatBarrier

\section{Conclusion}\label{chap4_sec:Conclusion}
A Markov process describes how uncertainty evolves, while a pair-copula Bayesian network organises how conditional dependencies fit together. The construction developed in this paper connects these perspectives within one probabilistic specification. Instead of choosing a graphical dependence structure separately from the stochastic dynamics, the finite-order Markov law determines the chronological graph and the conditional laws that generate its pair-copula factors. This gives a process-consistent route from a temporal model to a graphical representation and, ultimately, to conditional distributions that can be evaluated and used.

The distinction is particularly consequential beyond first order. A finite memory determines which states are relevant, but it does not make their conditional copulae invariant to the realised conditioning values. Our second-order example exhibits dependence that changes sign with the conditioning state. Its numerical study shows why preserving that variation matters, even when a constant-copula approximation has apparently satisfactory aggregate coverage. Conditional probability and interval assessments in important conditioning strata can differ markedly. The representation therefore preserves information needed for state-specific inference that a simplified specification can conceal.

The same induced structure organises computation. Exact observations identify the separators relevant to a query, after which Markov--Copula Bridge Inference combines the process-derived factors to produce conditional densities, quantiles and event probabilities. When long-lag transition kernels can be evaluated directly, eliminating intermediate states before quadrature reduces the arithmetic cost of a single bridge query from $O(mM^2)$ for dense messages to $O(M)$ at fixed resolution. The CIR experiments establish the consistency of these calculations with the underlying diffusion law. They also show why numerical validation of probability mass and tail accuracy matters when tightly concentrated short-step kernels are discretised.

These inferential gains translate naturally into decision-relevant quantities. Under a fitted CIR model for three-month Treasury yields, the later endpoint changes the reconstructed probability that an intermediate rate exceeded a specified threshold. The joint bridge additionally shows that repeated exceedance probabilities cannot generally be recovered by multiplying single-date probabilities. The results provide conditional uncertainty measures for retrospective exposure assessment, while the simulations under a known CIR law establish the behaviour of the reconstruction procedure independently of empirical calibration. In applications where decisions are made prospectively, the same framework uses the information available at the decision time and a transition law selected and validated for that purpose.

The present analysis also suggests several extensions that follow directly from its structure. Noisy or interval-valued evidence calls for likelihood propagation in place of exact-state screening. Higher-order applications invite richer estimation of conditioning-dependent copula factors, and evolving economic regimes motivate time-varying or augmented-state transition models. More generally, the conditional probabilities and expected losses delivered by the framework can serve as inputs to explicit sequential decision problems once admissible actions and costs have been specified. The resulting direction is to carry process-induced graphical dependence beyond representation and reconstruction toward state-dependent decisions under uncertainty.

\appendix
\section{Bessel representation of the stationary CIR time-copula}\label{app:technical_derivations}
\subsection{Bessel form of the stationary CIR time-copula}
For $\lambda>0$ and $z>0$, the noncentral chi-square density can be written as
\[
g_{\nu,\lambda}(z)=\frac12\exp\left\{-\frac{z+\lambda}{2}\right\}
\left(\frac{z}{\lambda}\right)^{\nu/4-1/2}
I_{\nu/2-1}(\sqrt{\lambda z}),
\]
whereas
\[
g_\nu(z)=\frac{1}{2^{\nu/2}\Gamma(\nu/2)}z^{\nu/2-1}\exp\{-z/2\}.
\]
Substituting $z=q_v/(1-\rho)$ and $\lambda=\rho q_u/(1-\rho)$ into \eqref{eq:cir_stationary_time_copula_chisquare} gives
\[
c_\Delta^{CIR}(u,v)=K_{\nu,\rho}(q_uq_v)^{1/2-\nu/4}
\exp\left\{-\frac{\rho(q_u+q_v)}{2(1-\rho)}\right\}
I_{\nu/2-1}\left(\frac{\sqrt{\rho q_uq_v}}{1-\rho}\right),
\]
with
\[
K_{\nu,\rho}=\frac{2^{\nu/2-1}\Gamma(\nu/2)}{1-\rho}\rho^{1/2-\nu/4}.
\]
The implementation evaluates \eqref{eq:cir_stationary_time_copula_chisquare} directly.

\section*{Data and code availability}
The empirical application uses the publicly available FRED series DGS3MO, ``Market Yield on U.S. Treasury Securities at 3-Month Constant Maturity, Quoted on an Investment Basis'', published by the Board of Governors of the Federal Reserve System and distributed through the Federal Reserve Bank of St. Louis \citep{FRED_DGS3MO}. No proprietary data are used. A frozen copy of the analysed series and a reproducibility notebook accompany this preprint as ancillary files. The ancillary materials also include code and results for the two-date conditional threshold calculation. The notebook and numerical source are supplied for reproducibility of the reported experiments.

\section*{Declaration of generative AI and AI-assisted technologies}
During preparation of the manuscript, OpenAI's ChatGPT was used to support manuscript revision. Responsibility for verification of the resulting text, mathematics, code and numerical outputs remains with the authors.

\bibliographystyle{plainnat}
\bibliography{references}
\end{document}